\documentclass[10pt,journal]{IEEEtran}
\usepackage[T1]{fontenc}
\usepackage{lmodern}

\usepackage{amsmath,amssymb,mathtools}
\usepackage{amsthm,booktabs,capt-of}
\usepackage[margin=1in]{geometry}
\newtheorem{theorem}{Theorem}
\newtheorem{proposition}{Proposition}
\newtheorem{lemma}{Lemma}
\newtheorem{corollary}{Corollary}
\newenvironment{proofsketch}{\begin{proof}[Proof sketch]}{\end{proof}}
\usepackage{tabularx}
\usepackage{graphicx}
\usepackage{xcolor}
\usepackage[expansion=true]{microtype}
\usepackage{enumitem}
\usepackage{pgfplots}
\usepackage{tikz}
\usepackage{float}
\usepackage{placeins}
\usepackage{hyperref}
\usepackage[nameinlink,capitalise,noabbrev]{cleveref}
\crefname{figure}{Fig.}{Figs.}
\Crefname{figure}{Fig.}{Figs.}
\usepgfplotslibrary{groupplots}
\usetikzlibrary{arrows.meta,calc,decorations.pathreplacing}
\pgfplotsset{compat=1.18}
\tikzset{
  smblock/.style={draw=black,fill=white,line width=.5pt,
    minimum width=16pt,minimum height=13pt,inner sep=0pt,
    outer sep=.25pt,font=\footnotesize},
  smcommon/.style={smblock,fill=black!18},
  smprivate/.style={smblock,fill=black!78,text=white},
  smchain/.style={line width=.55pt},
  smprivatechain/.style={smchain,dash pattern=on 1.65pt off 1.05pt},
  smflow/.style={-{Latex[length=4.5pt,width=3.5pt]},line width=.6pt},
  smnote/.style={font=\footnotesize\sffamily\mdseries,
    align=center,inner sep=.8pt},
  smaction/.style={smnote,font=\footnotesize\sffamily\bfseries,
    inner xsep=2.7pt,inner ysep=0pt,fill=white}
}

\hypersetup{
  colorlinks=true,
  linkcolor=blue!50!black,
  citecolor=blue!50!black,
  urlcolor=blue!50!black,
  pdftitle={Revisiting Optimal Selfish Mining: Revenue Bounds and Optimal Stationary Policies}
}

\setlist{nosep,leftmargin=*}
\allowdisplaybreaks
\makeatletter
\renewcommand{\@IEEEsectpunct}{.\ }
\makeatother

\newcommand{\REV}{\operatorname{REV}}
\newcommand{\E}{\mathbb{E}}
\newcommand{\Prb}{\mathbb{P}}
\newcommand{\ind}{\mathbf{1}}
\newcommand{\PiNext}{\Pi_{\mathrm{next}}}
\newcommand{\PiCycle}{\Pi_{\mathrm{cycle}}}

\title{Revisiting Optimal Selfish Mining:\\Revenue Bounds and Optimal Stationary Policies}
\author{Suhyeon Lee\thanks{A short version of this work has been accepted for \mbox{presentation}
at Financial Cryptography and Data Security (FC~2027)~\cite{leeFCshort}.}\thanks{Suhyeon Lee is with ShardLab, Seoul 06241, Republic of Korea, and also with Hashed Open Research, Seoul 06241, Republic of Korea (e-mail: \href{mailto:orion-alpha@korea.ac.kr}{orion-alpha@korea.ac.kr}).}}
\hypersetup{pdfauthor={Suhyeon Lee}}

\begin{document}
\maketitle

\begin{abstract}
Selfish mining showed that Bitcoin's proof-of-work protocol is not
incentive-compatible. Sapirshtein et al. then moved from one profitable
attack to the problem of finding a revenue-maximizing policy. This
optimal selfish mining problem has an infinite state space, which they
approximated with finite truncations. Their two finite models
differ only in the reward paid at the truncation boundary.
We give counterexamples showing that the upper model can
underestimate future rewards. Their proof assumes a finite mean
time until the attacker adopts the public chain and starts a new
cycle, a condition their model does not impose. We correct the
boundary reward and show that every policy in their class with
infinite mean cycle length earns zero relative revenue. We bound
the gap between the models' optimal average rewards. For each
candidate revenue level, both values converge to the infinite-state
value as the truncation level increases.
The reported upper bounds on optimal revenue remain valid in all cases
we reexamine. We certify tighter bounds. We also prove that a deterministic
stationary policy attains the optimum. A comparison with classical
random-walk stopping problems helps explain why a simple formula for
that policy remains difficult to find.
\end{abstract}

\section{Introduction}
\label{sec:introduction}

Incentive compatibility is fundamental to the security of public
blockchains.  Bitcoin's block rewards are designed to encourage miners
to follow the protocol and publish new blocks promptly.  However,
Eyal and Sirer~\cite{eyal2014majority} showed in 2014 that a mining
pool can benefit from withholding blocks.  They proposed \emph{selfish
mining}, a strategy that allows a pool to earn a larger share of
block rewards than its share of mining power.

Two years later, Sapirshtein, Sompolinsky, and Zohar
(SSZ)~\cite{sapirshtein2016optimal} used finite computations to search
for an optimal policy in an infinite-state model.  The pool
(the attacker) seeks to maximize its long-run share of block rewards,
or \emph{relative revenue}.  Any policy's revenue gives a lower
bound on the optimum.  An upper bound must hold for all policies.

SSZ test a candidate revenue level by solving a linear average-reward
problem.  Their two finite models limit the length of each competing
branch.  At the limit, the lower model forces the attacker to abandon
its branch.  The upper model pays a boundary reward that must cover
any policy's expected future reward.  SSZ state their convergence
result in the conference paper~\cite{sapirshtein2016optimal}.
Their numerical upper bounds rely on the boundary calculation in the
extended version~\cite{sapirshtein2015full}.

When the attacker catches up, the branches have equal length.
SSZ use the expected time to this first tie instead of the expected
length at the tie.  They also count only one of two symmetric ways
to leave a tie and return to it.  Both errors can underestimate
future rewards.  A third concerns how the formula weights the
attacker's rewards.

An attack cycle ends when the attacker adopts the public branch
and starts over.  The proof requires a finite expected time to
the end of the cycle.  SSZ require this only for the next action
other than waiting, which may leave the attack in progress.
We bound future rewards over complete cycles and show why the
bound applies to SSZ's original policy class.

We make three contributions:
\begin{enumerate}[label=\arabic*.]
  \item \emph{What fails.}  We give reachable counterexamples showing that the
        stated boundary reward is not an upper bound.
  \item \emph{How we repair it.}  A future-reward bound and complete attack cycles
        restore the upper guarantee for the original policy class.  We prove
        convergence with an explicit truncation bound and certify revised
        revenue intervals by finite Bellman checks.
  \item \emph{What else we prove.}  A deterministic stationary policy attains
        the optimum.  When behind, it waits only within a logarithmic region.
        We also show that an optimal policy need not be unique.
\end{enumerate}

\microtypesetup{expansion=false}
\paragraph*{Paper structure}
Section~\ref{sec:related} reviews how later work uses SSZ's results.
Section~\ref{sec:published} gives the model and counterexamples.
Section~\ref{sec:potential} corrects the bound.
Section~\ref{sec:convergence} proves convergence.
Section~\ref{sec:structure} studies optimal policies.
Section~\ref{sec:numerics} compares revenue bounds.
Section~\ref{sec:conclusion} concludes.

\section{Related Work}
\label{sec:related}

Later work uses SSZ's computation in two main ways.
Optimization and learning methods compare their policies with the reported
revenue curve~\cite{barzur2023werlman,barzur2020pto,hou2021squirrl,wang2021blockchainai}.
Other analyses use the reported policy, revenue, or mining share
needed for profitability as a reference
point~\cite{bahrani2024undetectable,bai2023multiple,bicer2023fortis,niu2020bitcoinng,sarenche2025timeaveraged}.
Most of these uses rely on a computed finite policy or its measured revenue.
The finite lower model and its policy revenues are unchanged.  The correction
concerns the upper model and its guarantee for the infinite-state optimum.

Zhang and Preneel use a version of SSZ's boundary reward in their
implementations for Nakamoto consensus, uniform tie breaking, and
unpredictable deterministic tie breaking~\cite{zhang2019common,zhang2019commoncode}.
We reassess their bounds on chain quality, the share of accepted
blocks mined by honest miners, in Section~\ref{sec:downstream}.

\section{Counterexamples to the Original Reward Bound}
\label{sec:published}

We first review SSZ's model~\cite{sapirshtein2015full}.  To calculate
the boundary reward, they use one expression when the attacker is
tied or ahead and another when the attacker is behind.  We give a
counterexample for each case and identify three errors in the derivation.

\subsection{Model and Reward Calculation}

\begin{figure}[!t]
\centering
\begingroup
\begin{tikzpicture}[x=1pt,y=1pt]
\newcommand{\snapshot}[4]{\begin{scope}[shift={(#1,#2)}]
    \node[smcommon] (#3c) at (0,0) {\(C\)};
    \ifcase#4\node[smblock] (#3h) at (28,9) {\(H\)};
      \node[smprivate] (#3a) at (28,-9) {\(A_1\)};
      \node[smprivate] (#3b) at (54,-9) {\(A_2\)};
      \draw[smchain] (#3c.east)--(#3h.west);
      \draw[smprivatechain] (#3c.east)--(#3a.west) (#3a.east)--(#3b.west);
    \or
      \node[smblock] (#3h) at (28,0) {\(H\)};
      \draw[smchain] (#3c.east)--(#3h.west);
    \or
      \node[smblock] (#3a) at (28,0) {\(A_1\)};
      \node[smblock] (#3b) at (54,0) {\(A_2\)};
      \draw[smchain] (#3c.east)--(#3a.west) (#3a.east)--(#3b.west);
    \or
      \node[smblock] (#3h) at (28,9) {\(H\)};
      \node[smblock] (#3a) at (28,-9) {\(A_1\)};
      \node[smprivate] (#3b) at (54,-9) {\(A_2\)};
      \draw[smchain] (#3c.east)--(#3h.west) (#3c.east)--(#3a.west);
      \draw[smprivatechain] (#3a.east)--(#3b.west);
    \fi
  \end{scope}}
\path[use as bounding box] (0,-73) rectangle (227,72);
\node[smnote] at (36,36) {Current state};
\snapshot{9}{3}{initial}{0}
\node[smnote] at (36,-25) {\(a=2,\ h=1\)};
\node[smnote] at (36,-36) {\(f=\mathsf{relevant}\)};
\draw[smchain] (75,3)--(84,3) (84,56)--(84,-56);
\foreach \level/\choice in {56/adopt,23/override,-13/match,-56/wait}{
  \draw[smflow] (84,\level)--(149,\level);
  \node[smaction] at (115.5,\level) {\choice};}
\snapshot{162}{56}{take}{1}
\snapshot{162}{23}{replace}{2}
\snapshot{162}{-13}{tie}{3}
\snapshot{162}{-56}{keep}{0}
\end{tikzpicture}
\endgroup
\caption{The attacker has withheld \(A_1\) and \(A_2\) when \(H\) extends the common tip \(C\). Dark blocks are private.}
\label{fig:action-choices}
\end{figure}
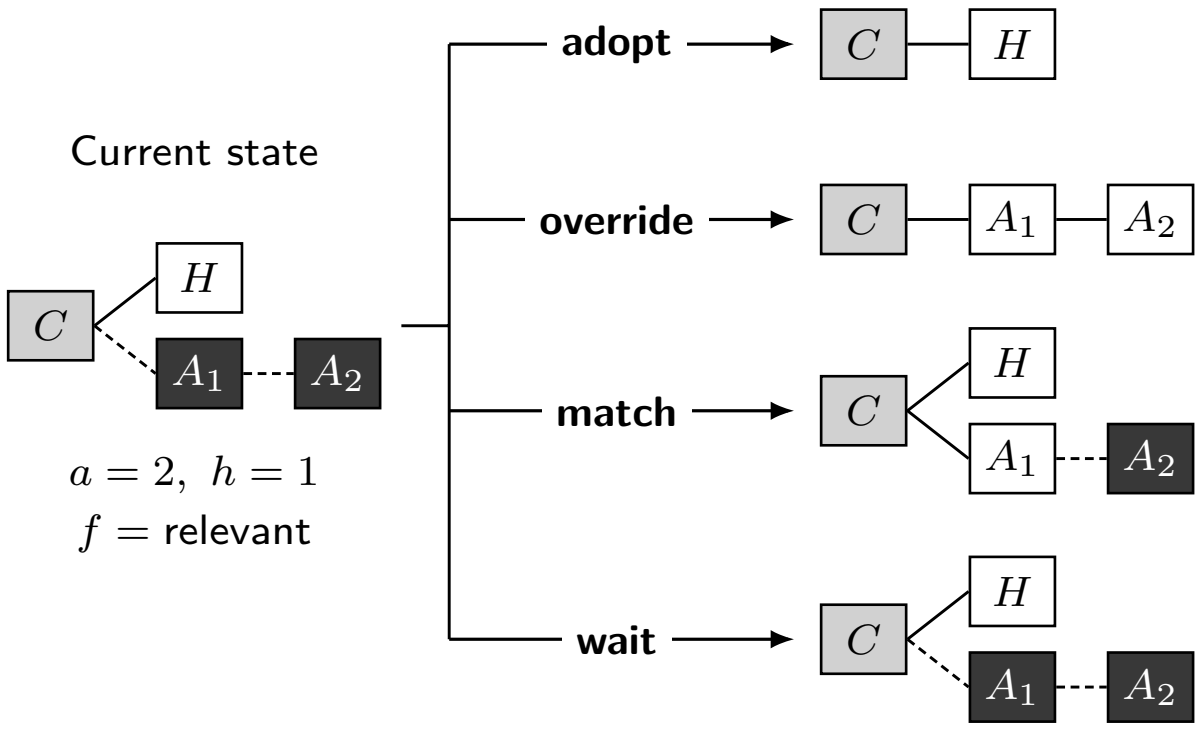

One miner or pool (the attacker) may withhold blocks.
In state \(s=(a,h,f)\), \(a\) and \(h\) are the attacker and honest
branch lengths from the last common block.  The label \(f\) is
\(\mathsf{relevant}\) for a new honest block open to a match,
\(\mathsf{active}\) for a public race between equal-length branches,
and \(\mathsf{irrelevant}\) otherwise.  The attacker has four actions:
\begin{itemize}[leftmargin=1.8em,itemsep=1pt,topsep=2pt,parsep=0pt]
  \item \textsf{adopt}, which is always available, discards the private branch
        and accepts the public branch as the new common chain.
  \item \textsf{override}, available when \(a>h\), publishes \(h+1\) private
        blocks and makes the attacker's branch the new longest public chain.
  \item \textsf{match}, available when \(f=\mathsf{relevant}\) and \(a\ge h\),
        publishes \(h\) private blocks and starts a race between two public
        branches of equal length.
  \item \textsf{wait} publishes no new blocks and continues mining on the
        attacker's branch until the next block is found.
\end{itemize}
\Cref{fig:action-choices} shows the four choices before the next
block is found.  Whenever the common chain grows, \(a\) and \(h\) are measured from
its new tip.

After \textsf{match} or \textsf{wait} in a race, an attacker block
keeps the race active.  An honest block ends it and credits \(h\)
blocks to the attacker if it extends the attacker's branch.

Let \(\alpha\) be the attacker's share of the total mining power.  The
attacker and the honest miners find the next block with probabilities
\(p\) and \(q\), respectively, where
\[
  p:=\alpha,\qquad q:=1-\alpha,\qquad 0<p<\tfrac12,
\]
and \(\gamma\in[0,1]\) is the fraction of honest mining power that
follows the attacker's branch in a tie.  The rewards \(r_A\) and
\(r_H\) count accepted blocks mined by the attacker and the honest
miners, respectively.  We use SSZ's transition and reward
rules~\cite[Table~1]{sapirshtein2016optimal}.

We write \(\Prb\) for probability and \(\E\) for expectation.  A
subscript identifies the starting condition or policy when needed.
An action is feasible if the model allows it in the current state.
A policy chooses among the feasible actions.  A stationary policy
bases its choice only on the current state.  A deterministic
stationary policy chooses the same action on every visit to that
state.  A state is reachable if some feasible policy visits it with
positive probability.

Let \(r_t=(r_{A,t},r_{H,t})\) be the rewards at decision \(t\ge0\).
Under policy \(\pi\), the attacker's long-run share of accepted
blocks is its relative revenue
\[
  \REV(\pi)
  :=\E\!\left[
    \liminf_{N\to\infty}
    \frac{\sum_{t=0}^{N-1}r_{A,t}}
         {\sum_{t=0}^{N-1}(r_{A,t}+r_{H,t})}
  \right].
\]
Using the \(\liminf\) allows for policies whose share does not converge.

To test whether the attacker's share exceeds \(\rho\in[0,1]\),
we compare its accepted block count with \(\rho\) times the total
number of accepted blocks.  This gives the transformed reward
\begin{equation}
  w_\rho(r_A,r_H)
  =(1-\rho)r_A-\rho r_H
  =r_A-\rho(r_A+r_H).
  \label{eq:transformed}
\end{equation}
\noindent Each accepted attacker block contributes \(1-\rho\) to
\(w_\rho\), and each accepted honest block contributes \(-\rho\).

A cycle starts after \textsf{adopt} and ends with the next
\textsf{adopt}, including its reward.  Its first state is
\((1,0,\mathsf{irrelevant})\) if the attacker finds the first block
and \((0,1,\mathsf{irrelevant})\) otherwise.  Neither \textsf{match}
nor \textsf{override} ends a cycle.

Let \(\tau_{\mathsf{adopt}}\) count decisions in a cycle and \(R_A,R_H\)
count accepted attacker and honest blocks.  The cycle reward is
\[
  \sum_{t=0}^{\tau_{\mathsf{adopt}}-1} w_\rho(r_t)
  = R_A-\rho(R_A+R_H).
\]
For \(R_A+R_H>0\), this sum is positive exactly when the attacker's
share in that cycle exceeds \(\rho\).

Each \textsf{adopt} resets the process, so successive cycles are
independent and identically distributed under a stationary policy.
If the mean cycle length is finite, the renewal-reward theorem implies
that relative revenue exceeds \(\rho\) exactly when the expected cycle
reward is positive.

The two finite models limit each branch to \(T\) blocks.  They
agree until \(\max\{a,h\}=T\), when both force \textsf{adopt}.
The lower (under-paying) model pays the usual reward \(-\rho h\).
The upper (over-paying) model replaces it with a boundary reward.
For any continuation with finite mean time to the next \textsf{adopt},
this reward must cover the expected transformed reward through
that action.

Let \(d=h-a\) be the deficit, positive when the attacker is behind.
Write \(\delta=q-p=1-2p\) for the drift of the deficit when the
attacker withholds all blocks, and let \(x=p/q\).
SSZ give the following boundary reward in their extended
version~\cite[eq.~(7)]{sapirshtein2015full} and repeat the \(h>a\) case
in their proof~\cite[eq.~(28)]{sapirshtein2015full}.
\begin{flalign}
&\widehat U_\rho(a,h) ={} && \notag\\[-2pt]
&\medmuskip=3mu\relax
\left\{\begin{array}{@{}l@{\enspace}l@{}}
(1-\rho)\dfrac{pq}{\delta^2}
+\dfrac12\Bigl(\dfrac{a-h}{\delta}+a+h\Bigr),&a\ge h,\\[1.65ex]
(1-x^d)(-\rho h)+x^d(1-\rho)\Bigl(\dfrac{pq}{\delta^2}+\dfrac d\delta\Bigr),
&h>a.
\end{array}\right.&&
\label{eq:stated}
\end{flalign}
\begin{figure*}[!t]
\centering
\begingroup
\tikzset{
  separator/.style={draw=black!78,line width=.42pt},
  outline/.style={draw=black,line width=.47pt},
  smnewhonest/.style={smblock,fill=black!8},
  smpanel/.style={font=\small\bfseries,anchor=west},
  smresult/.style={
    font=\small,
    align=center,
    inner xsep=0.5pt,
    inner ysep=0.5pt
  }
}

\begin{tikzpicture}[x=.07\linewidth,y=24pt]
  \path[use as bounding box] (-0.39,-3.25) rectangle (13.40,2.40);
  \node[smpanel] at (0,2.15)
    {(a) Distinguishing catch-up duration from tie height};

  \node[smcommon] (c0) at (0,0) {\(C\)};
  \node[smblock] (h1) at (0.72,0.53) {\(H\)};
  \node[smblock] (h2) at (1.30,0.53) {\(H\)};
  \node[smnote]   (hd) at (1.82,0.53) {$\cdots$};
  \node[smblock] (h3) at (2.34,0.53) {\(H\)};
  \node[smprivate] (a1) at (0.72,-0.53) {\(A\)};
  \node[smnote]     (ad) at (1.30,-0.53) {$\cdots$};
  \node[smprivate] (a2) at (1.82,-0.53) {\(A\)};
  \draw[smchain] (c0.east)--(h1.west);
  \draw[smchain] (h1.east)--(h2.west);
  \draw[smchain] (h2.east)--(hd.west);
  \draw[smchain] (hd.east)--(h3.west);
  \draw[smprivatechain] (c0.east)--(a1.west);
  \draw[smprivatechain] (a1.east)--(ad.west);
  \draw[smprivatechain] (ad.east)--(a2.west);
  \node[smnote] at (1.28,1.18) {public height $h$};
  \node[smnote] at (1.10,-1.18) {private height $a=h-d$};

  \draw[smflow] (3.00,0)--(4.05,0);
  \node[smnote] at (5.16,1.18) {on paths that reach the first tie};

  \node[smcommon] (tc) at (4.42,0) {\(C\)};

  \node[smblock] (th1) at (5.12,0.53) {\(H\)};
  \node[smnote]   (thd) at (5.64,0.53) {$\cdots$};
  \node[smblock] (th2) at (6.16,0.53) {\(H\)};
  \node[smblock] (th3) at (6.74,0.53) {\(H\)};
  \node[smnewhonest] (th4) at (7.48,0.53) {\(H\)};
  \node[smnote]      (thd2) at (8.10,0.53) {$\cdots$};
  \node[smnewhonest] (th5) at (8.76,0.53) {\(H\)};
  \node[smnewhonest] (th6) at (9.52,0.53) {\(H\)};
  \draw[smchain] (tc.east)--(th1.west);
  \draw[smchain] (th1.east)--(thd.west);
  \draw[smchain] (thd.east)--(th2.west);
  \draw[smchain] (th2.east)--(th3.west);
  \draw[smchain] (th3.east)--(th4.west);
  \draw[smchain] (th4.east)--(thd2.west);
  \draw[smchain] (thd2.east)--(th5.west);
  \draw[smchain] (th5.east)--(th6.west);

  \node[smprivate] (ta1) at (5.12,-0.53) {\(A\)};
  \node[smnote]     (tad) at (5.64,-0.53) {$\cdots$};
  \node[smprivate] (ta2) at (6.16,-0.53) {\(A\)};
  \node[smprivate] (ta3) at (6.74,-0.53) {\(A\)};
  \node[smprivate] (ta4) at (7.32,-0.53) {\(A\)};
  \node[smprivate] (ta5) at (7.90,-0.53) {\(A\)};
  \node[smnote]     (tad2) at (8.42,-0.53) {$\cdots$};
  \node[smprivate] (ta6) at (8.94,-0.53) {\(A\)};
  \node[smprivate] (ta7) at (9.52,-0.53) {\(A\)};
  \draw[smprivatechain] (tc.east)--(ta1.west);
  \draw[smprivatechain] (ta1.east)--(tad.west);
  \draw[smprivatechain] (tad.east)--(ta2.west);
  \draw[smprivatechain] (ta2.east)--(ta3.west);
  \draw[smprivatechain] (ta3.east)--(ta4.west);
  \draw[smprivatechain] (ta4.east)--(ta5.west);
  \draw[smprivatechain] (ta5.east)--(tad2.west);
  \draw[smprivatechain] (tad2.east)--(ta6.west);
  \draw[smprivatechain] (ta6.east)--(ta7.west);

  \node[smnote,anchor=west] at (9.88,0.76)
    {honest miners add $J$ blocks};
  \node[smnote,anchor=west] at (9.88,-0.76)
    {attacker adds $J+d$ blocks};
  \node[smnote,anchor=west,font=\footnotesize\sffamily\bfseries] at (9.88,0)
    {both heights are $h+J$};

\begin{scope}[xshift=0.36cm]
  \node[smresult] at (2.78,-1.84) {\textit{SSZ's term (catch-up time)}};
  \node[smresult] at (9.21,-1.84) {\textit{Corrected term (height at the first tie)}};
  \node[smresult] at (5.82,-1.84) {$\displaystyle\longrightarrow$};
  \node[smresult] at (2.78,-2.64)
    {$\displaystyle \E[2J+d\mid\text{tie reached}]=\frac{d}{\delta}$};
  \node[smresult] at (9.21,-2.64)
    {$\displaystyle \E[h+J\mid\text{tie reached}]=h+\frac{pd}{\delta}$};
  \draw[separator] (0.56,-2.16)--(5.00,-2.16);
  \draw[separator] (6.43,-2.16)--(11.99,-2.16);
\end{scope}
\end{tikzpicture}

\vspace{8pt}

\begin{tikzpicture}[x=.074\linewidth,y=25.3pt]
  \path[use as bounding box] (-0.25,-4.15) rectangle (12.55,2.90);
  \node[smpanel] at (0.04,2.65)
    {(b) Accounting for two symmetric returned-excursion families};

  \node[smcommon] (sc) at (0,0) {\(C\)};
  \node[smblock] (sh1) at (0.72,0.45) {\(H\)};
  \node[smblock] (sh2) at (1.30,0.45) {\(H\)};
  \node[smprivate] (sa1) at (0.72,-0.45) {\(A\)};
  \node[smprivate] (sa2) at (1.30,-0.45) {\(A\)};
  \draw[smchain] (sc.east)--(sh1.west);
  \draw[smchain] (sh1.east)--(sh2.west);
  \draw[smprivatechain] (sc.east)--(sa1.west);
  \draw[smprivatechain] (sa1.east)--(sa2.west);
  \node[smnote] at (0.78,-1.05) {start at a tie};

  \coordinate (split) at ($(sh2.east)!0.5!(sa2.east)$);

  \draw[smflow] (split) to[out=30,in=180] (3.25,1.15);
  \node[smnote] at (2.06,1.98) {attacker finds the next block\\probability $p$};
  \node[smcommon] (uc) at (3.55,1.15) {\(C\)};
  \node[smblock] (uh1) at (4.25,1.58) {\(H\)};
  \node[smblock] (uh2) at (4.83,1.58) {\(H\)};
  \node[smprivate] (ua1) at (4.25,0.72) {\(A\)};
  \node[smprivate] (ua2) at (4.83,0.72) {\(A\)};
  \node[smprivate] (ua3) at (5.41,0.72) {\(A\)};
  \draw[smchain] (uc.east)--(uh1.west);
  \draw[smchain] (uh1.east)--(uh2.west);
  \draw[smprivatechain] (uc.east)--(ua1.west);
  \draw[smprivatechain] (ua1.east)--(ua2.west);
  \draw[smprivatechain] (ua2.east)--(ua3.west);
  \node[smnote] at (4.55,0.22) {attacker is one block ahead};
  \draw[smflow] (5.87,1.15)--(8.48,1.15);
  \node[smnote,anchor=south] at (7.20,1.34)
    {eventual return to the tie\\probability $1$};

  \draw[smflow] (split) to[out=-30,in=180] (3.25,-1.35);
  \node[smnote] at (1.91,-2.12) {honest miner finds the next block\\probability $q$};
  \node[smcommon] (lc) at (3.55,-1.35) {\(C\)};
  \node[smblock] (lh1) at (4.25,-0.92) {\(H\)};
  \node[smblock] (lh2) at (4.83,-0.92) {\(H\)};
  \node[smblock] (lh3) at (5.41,-0.92) {\(H\)};
  \node[smprivate] (la1) at (4.25,-1.78) {\(A\)};
  \node[smprivate] (la2) at (4.83,-1.78) {\(A\)};
  \draw[smchain] (lc.east)--(lh1.west);
  \draw[smchain] (lh1.east)--(lh2.west);
  \draw[smchain] (lh2.east)--(lh3.west);
  \draw[smprivatechain] (lc.east)--(la1.west);
  \draw[smprivatechain] (la1.east)--(la2.west);
  \node[smnote] at (4.72,-2.48) {attacker is one block behind};
  \draw[smflow] (5.87,-1.35)--(8.48,-1.35);
  \node[smnote,anchor=south] at (7.20,-1.16)
    {eventual return to the tie\\probability $p/q$};

  \draw[outline] (8.80,0.54) rectangle (12.08,1.76);
  \draw[outline] (8.80,-1.96) rectangle (12.08,-0.74);
  \node[smresult] at (10.44,1.15) {{\footnotesize\sffamily Path-family probability}\\[2pt]$p\times1=p$};
  \node[smresult] at (10.44,-1.35) {{\footnotesize\sffamily Path-family probability}\\[2pt]$q\times(p/q)=p$};
  \draw[separator] (0.14,-2.90)--(12.08,-2.90);
  \node[smresult] at (6.12,-3.53)
    {\textit{Sum of the two path-family contributions}\qquad
     $\displaystyle \frac{pq}{\delta^2}+\frac{pq}{\delta^2}=\frac{2pq}{\delta^2}$};
\end{tikzpicture}
\endgroup
\caption{Two corrected reward terms.  \(C\), \(H\), and \(A\) denote the common tip,
an honest block, and a withheld attacker block.}
\label{fig:payment-repair}
\end{figure*}
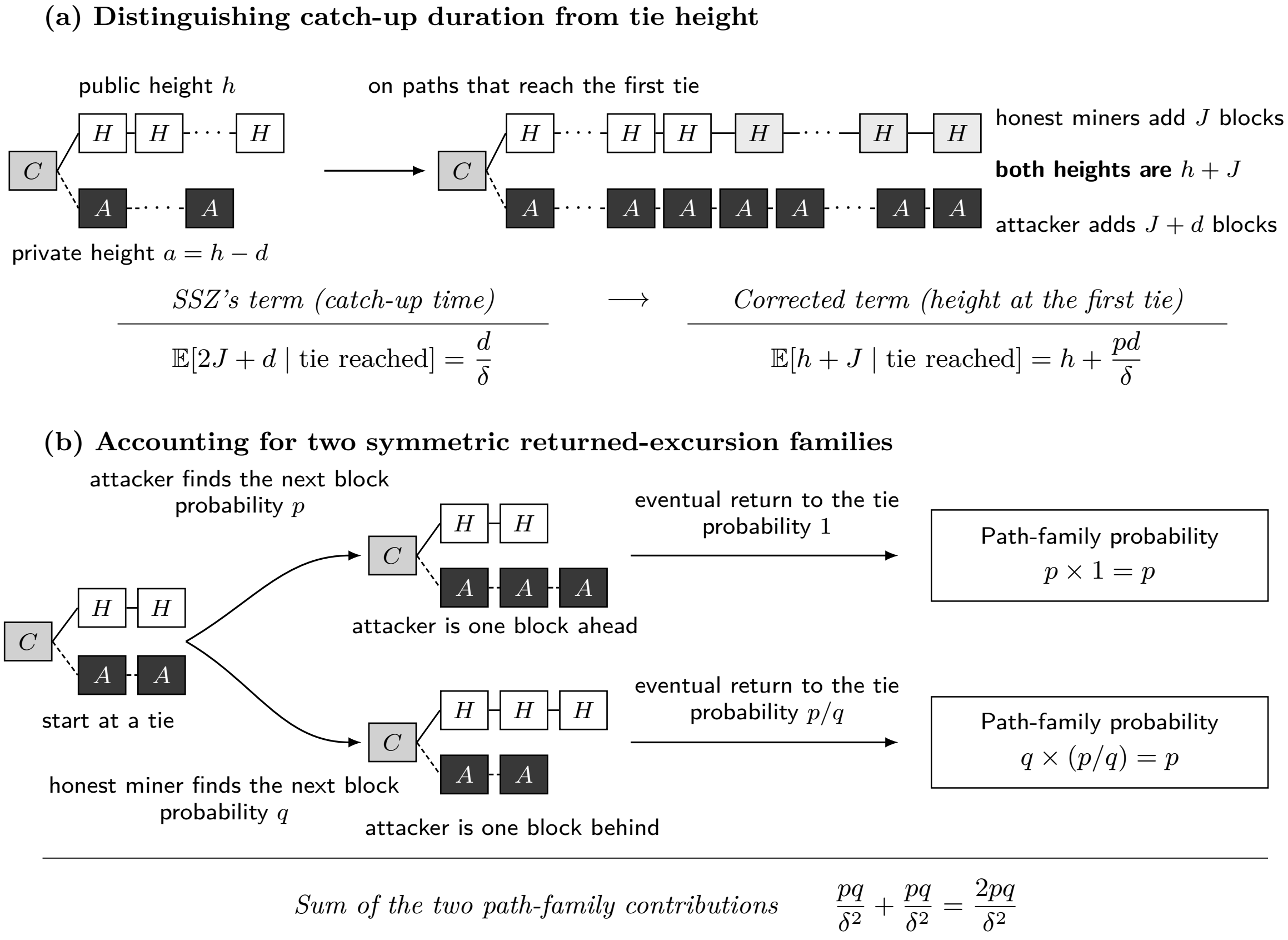

\begin{table*}[!t]
\centering
\caption{Three corrections to the boundary reward.}
\label{tab:formula-repair}
\renewcommand{\tabularxcolumn}[1]{m{#1}}
\small
\setlength{\tabcolsep}{6pt}
\begin{tabularx}{\linewidth}{@{}lcc>{\raggedright\arraybackslash}X@{}}
\toprule
Term & Stated~\eqref{eq:stated} & Corrected~\eqref{eq:corrected-potential} & Reason for the correction\\
\midrule
Returned excursions
  & \(\dfrac{pq}{\delta^2}\) & \(\dfrac{2pq}{\delta^2}\)
  & Two symmetric families of paths return to a tie. Each contributes \(pq/\delta^2\).\\
\addlinespace[5pt]
Tie height after catch-up
  & \(\dfrac{d}{\delta}\) & \(h+\dfrac{pd}{\delta}\)
  & Conditional on catch-up, \(d/\delta\) is the mean time to the tie. The reward depends on the tie height.\\
\addlinespace[5pt]
Scope of \(1-\rho\) for \(a\ge h\)
  & First term only & All attacker terms
  & The left-hand side of \cite[eq.~(27)]{sapirshtein2015full} weights the entire expectation.\\
\bottomrule
\end{tabularx}
\end{table*}

\subsection{Counterexamples}
\label{sec:repair}

We test each branch of \cref{eq:stated} at \(\rho=0\).  The reward
counts accepted attacker blocks, so stopping early gives a lower
bound on the reward through the next \textsf{adopt}.

\begin{proposition}[Counterexamples to the stated boundary bound]
\label{prop:counterexamples}
Neither branch of \cref{eq:stated} is a valid upper bound on future rewards.
\end{proposition}

\begin{proof}
\emph{The \(h>a\) branch.}
Set
\[
  p=\frac14,\qquad \rho=0,\qquad (a,h)=(8,9).
\]
If the attacker waits, eight attacker blocks followed by nine honest
blocks lead to \((8,9)\) with positive probability.  The attacker
is now one block behind.  It waits until it leads by one block
(\(d=-1\)) or falls three blocks behind (\(d=3\)).  It selects
\textsf{override} in the first case and \textsf{adopt} in the second.
Let \(O\) denote reaching \(d=-1\) first and \(N_H\) the number
of new honest blocks before stopping.  Appendix~\ref{app:counterexample-high}
gives
\[
  \Prb(O)=\frac1{10},
  \qquad
  \E[N_H\mid O]=\frac35.
\]
On \(O\), the attacker publishes one block more than the honest
branch length \(9+N_H\).  The expected reward through stopping is
\[
  \Prb(O)\left(10+\E[N_H\mid O]\right)
  =\frac1{10}\left(10+\frac35\right)
  =\frac{53}{50}
  >\frac{11}{12},
\]
where \(11/12\) is the stated reward from \cref{eq:stated}.  The gap is
\(43/300>0\), so the \(h>a\) branch is not an upper bound.

\emph{The \(a\ge h\) branch.}
Set
\[
\begin{gathered}
p=\frac1{10},\quad \gamma=1,\quad \rho=0,\\
  (a,h,f)=(2,2,\mathsf{relevant}).
\end{gathered}
\]
Two attacker blocks followed by two honest blocks lead to this tie
under the policy in Appendix~\ref{app:counterexample-low}.  The policy
selects \textsf{match} at the tie.  We stop at the first \textsf{adopt}
or the first \textsf{override} with \(a=h+1\), whichever comes first.
Appendix~\ref{app:counterexample-low} lists the 14 possible decision
states up to that point and reduces their value equations to one
unknown.  The expected reward through the stopping action exceeds
\(137/64\), the value given by \cref{eq:stated}.  Thus the
\(a\ge h\) branch also underestimates the expected reward.
\microtypesetup{expansion=true}
\end{proof}

\noindent
For SSZ's \(T=95\)~\cite{sapirshtein2015full}, start at \((94,95)\)
with \(p=1/3\), \(\gamma=0\), and \(\rho=0.33707\).  Use the rule
for \((8,9)\) and select \textsf{adopt} immediately after \textsf{override}.
Appendix~\ref{app:counterexample-t95} gives an expected transformed
reward of about \(-13.582975\) through adoption, whereas
\cref{eq:stated} gives \(-14.3535\).

These examples show that the reward can be too low at individual
states.  In \cref{subsec:corrected-intervals}, we check whether the
reported upper bounds on optimal revenue still hold.

\microtypesetup{expansion=false}
\subsection{Three Issues in the Calculation}

\Cref{tab:formula-repair} summarizes the three corrections.
\Cref{fig:payment-repair}(a) shows why the time to a tie differs
from its height.  The attacker starts \(d>0\) blocks behind and
withholds all blocks.  If the honest miners find \(J\) blocks before
the first tie, the attacker finds \(J+d\).  The tie occurs after
\(2J+d\) blocks, at height \(h+J\).  Swapping \(p\) and \(q\)
makes catch-up certain and multiplies the probability of every
path to the first tie by \(x^{-d}\).  Given catch-up, the deficit
thus falls by \(\delta\) per step on average.  The mean time
\(d/\delta\) gives a mean of \(pd/\delta\) for \(J\) and a mean
height of \(h+pd/\delta\).
The original formula uses the expected time \(d/\delta\)
instead~\cite[eq.~(28)]{sapirshtein2015full}.

A returned excursion is a path from one tie to the next.
\Cref{fig:payment-repair}(b) separates these paths according to
which branch leads between ties.  Either branch can lead, and
both groups contribute equally to the expected increase in height.

Each accepted attacker block contributes \(1-\rho\) to \(w_\rho\).
For \(a\ge h\), the derivation~\cite[Appendix~C, eq.~(27)]{sapirshtein2015full}
applies this factor to the entire expectation on the left but
only to the first term on the right, as in \cite[eq.~(7)]{sapirshtein2015full}.
For \(\rho>0\), weighting only the first term can give a larger
value.  We apply the factor to all attacker rewards.

\section{A Corrected Bound on Future Rewards}
\label{sec:potential}

We check the corrected formula for each feasible action and
extend the bound through the next \textsf{adopt}.

\subsection{The Corrected Formula}

Our bound \(U_\rho(s)=U_\rho(a,h)\) on the expected total
transformed reward is independent of \(f\).  The highlighted terms
account for both ways to return to a tie and the expected height
of the first tie in \cref{fig:payment-repair}.
\begin{flalign}
&\begin{aligned}
&U_\rho(a,h) ={}\\[-2pt]
&\begin{cases}
(1-\rho)\left(\textcolor{blue!60!black}{\boldsymbol{\dfrac{2pq}{\delta^2}}}+\dfrac{qa-ph}{\delta}\right),&a\ge h,\\[1.55ex]
\begin{aligned}[t]
&(1-x^d)(-\rho h)\\
&\quad{}+x^d(1-\rho)\left(\textcolor{blue!60!black}{\boldsymbol{\dfrac{2pq}{\delta^2}}}+\textcolor{blue!60!black}{\boldsymbol{h+\dfrac{pd}{\delta}}}\right),
\end{aligned}&h>a.
\end{cases}
\end{aligned}&&
\label{eq:corrected-potential}
\end{flalign}
For \(a\ge h\), the identity
\[
  \frac{qa-ph}{\delta}=\frac12\left(\frac{a-h}{\delta}+a+h\right)
\]
shows which term in \cref{eq:stated} also needs the factor \(1-\rho\).
Each accepted attacker block contributes \(1-\rho\) to \(w_\rho\),
so this factor multiplies the entire sum.

For \(h>a\), withholding all blocks gives a tie with probability
\(x^d\), by the path calculation above.  Paths that never reach a
tie contribute \((1-x^d)(-\rho h)\).  On the other paths, the mean
height of the last tie is the mean height of the first, \(h+pd/\delta\),
plus the mean gain over all returns, \(2pq/\delta^2\), as shown in
\cref{fig:payment-repair}.  In \cref{app:bellman}, we use
\(h+pd/\delta=(qh-pa)/\delta\).

If the attacker finds the first block after a tie, the branches
return to a tie with probability one.  If an honest miner finds it,
they return with probability \(x\).  The two ways to return have
probabilities \(p\) and \(qx=p\).  The probability of no return is
\(1-2p=\delta\).  SSZ use \(1-x\) instead~\cite[proof of Lemma~13]{sapirshtein2015full}.

In \cref{app:bellman}, we derive the same expected increase in
height, \(2pq/\delta^2\), from Eq.~(51) of Sarenche et
al.~\cite[Appendix~F, Lemma~13]{deepgrid}.

This calculation assumes that the attacker withholds every block.
A bound on optimal revenue must also cover policies that publish
blocks during the cycle.

\subsection{Statewise and Cycle Bounds}

\Cref{thm:supersolution} gives a one-step inequality for each
feasible action.  \Cref{cor:cycle-bound} applies it repeatedly
to bound the expected transformed reward through the next \textsf{adopt}.

For state \(s\) and feasible action \(u\), write
\[
  g_\rho(s,u)
  :=\E\!\left[w_\rho(r_A,r_H)\mid s,u\right]
\]
for the expected one-step transformed reward.
For \textsf{adopt}, the cycle ends and \(U_\rho\) need only cover
this reward.  For any other action, it must also cover the expected
value of \(U_\rho\) at the next state.

\begin{theorem}[Statewise upper bound]
\label{thm:supersolution}
Let \(U_\rho\) be the function in \cref{eq:corrected-potential}.
Fix \(0<p<1/2\) and \mbox{\(\rho,\gamma\in[0,1]\)}.  For every reachable state \(s\)
and every feasible action \(u\) at \(s\),
\[
U_\rho(s)\ge
\begin{cases}
g_\rho(s,u),&u=\textsf{adopt},\\[0.4ex]
g_\rho(s,u)+\E\!\left[U_\rho(S')\mid s,u\right],
  &u\ne\textsf{adopt},
\end{cases}
\]
where \(S'\) is the state after the action and the next block discovery.
\end{theorem}

\begin{proofsketch}
For each action, we subtract the right side from the left and
call the difference the residual.  A public race remains active
only if the attacker finds the next block, so every reachable
active state has \(a>h\).  \Cref{app:bellman} lists the residuals
and shows that each is nonnegative.
\end{proofsketch}

Let \(\tau_{\mathsf{adopt}}\) count the decisions through the next
\textsf{adopt}, including that ending action.  If the first action is
\textsf{adopt}, \(\tau_{\mathsf{adopt}}=1\).

\begin{corollary}[Reward bound through the next \textsf{adopt}]
\label{cor:cycle-bound}
For any feasible policy \(\pi\) starting from \(s\) with
\(\E_s^\pi[\tau_{\mathsf{adopt}}]<\infty\),
\begin{equation}
  \E_s^\pi\!\left[
    \sum_{t=0}^{\tau_{\mathsf{adopt}}-1}w_\rho(r_t)
  \right]
  \le U_\rho(s).
  \label{eq:continuation-bound}
\end{equation}
\end{corollary}

\begin{proofsketch}
The intermediate \(U_\rho\) terms cancel in expectation, leaving
\(U_\rho(s)\) as the bound on the expected reward.
\Cref{app:bellman} justifies the sum up to the random stopping time.
\end{proofsketch}

\section{From Finite Bounds to the Infinite Optimum}
\label{sec:convergence}

In both finite models, a cycle ends if either branch reaches the
truncation boundary.  In the original model, the cycle can continue.
To apply \cref{cor:cycle-bound}, we need a finite expected time to
the next \textsf{adopt}.

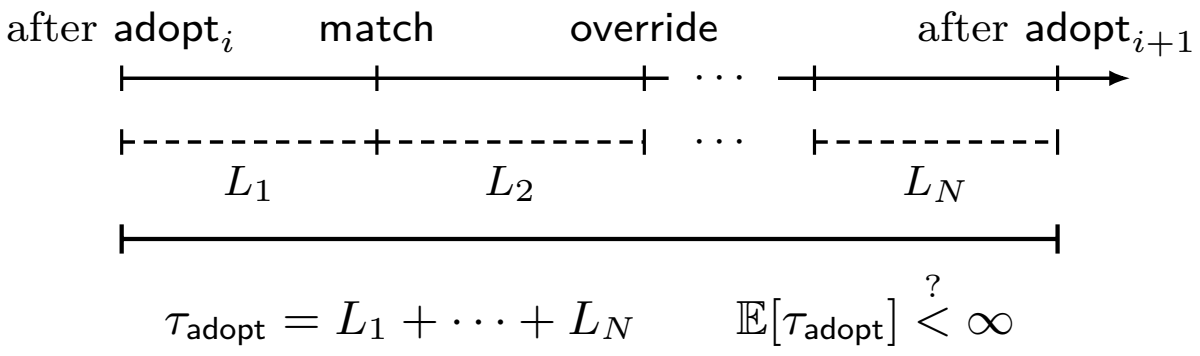
\begin{figure}[ht]
\centering
\begin{tikzpicture}[
  x=.01\linewidth,y=1pt,
  every node/.style={font=\footnotesize,inner sep=.8pt},
  timeline/.style={draw=black,line width=.65pt},
  tick/.style={draw=black,line width=.6pt},
  shortspan/.style={draw=black,dash pattern=on 2.5pt off 1.65pt,
    line width=.65pt},
  longspan/.style={draw=black,line width=.8pt}
]
\draw[timeline] (11,0) -- (56,0);
\draw[timeline,-{Latex[length=4pt]}] (65,0) -- (94,0);
\foreach \x in {11,32,54,68,88}
  \draw[tick] (\x,-2.4) -- (\x,2.4);
\node[anchor=base] at (11,7) {after \(\textsf{adopt}_i\)};
\node[anchor=base] at (32,7) {\textsf{match}};
\node[anchor=base] at (54,7) {\textsf{override}};
\node[anchor=base] at (88,7) {after \(\textsf{adopt}_{i+1}\)};
\node at (60.5,0) {$\cdots$};

\foreach \left/\right/\mid/\lab in
  {11/32/21.5/1,32/54/43/2,68/88/78/N} {
  \draw[shortspan] (\left,-12) -- (\right,-12);
  \node[anchor=base] at (\mid,-22) {\(L_{\lab}\)};
}
\foreach \x in {11,32,54,68,88}
  \draw[tick] (\x,-9.6) -- (\x,-14.4);
\node at (60.5,-12) {$\cdots$};
\draw[longspan] (11,-27.5) -- (11,-33)
               (11,-30.25) -- (88,-30.25)
               (88,-27.5) -- (88,-33);
\node[anchor=north,font=\small] at (49.5,-35)
  {\(\tau_{\mathsf{adopt}}=L_1+\cdots+L_N
    \qquad \E[\tau_{\mathsf{adopt}}]\overset{?}{<}\infty\)};
\end{tikzpicture}
\caption{Each \(L_j\) counts decisions through the next action other than
\textsf{wait}.  A cycle spans a random number \(N\) of these intervals and
ends only at the next \textsf{adopt}.}
\label{fig:stopping-intervals}
\end{figure}

SSZ use their Lemma~8 to express average rewards in terms of a
renewal cycle~\cite[proof of Proposition~3, Part~II]{sapirshtein2015full}.
They require finite mean time from each reachable state to the next
action other than \textsf{wait}.  Each such action ends one interval
in \cref{fig:stopping-intervals}.  Since \textsf{match} and \textsf{override}
can leave the cycle in progress, we must also account for the random
number of intervals per cycle.

We first prove convergence for policies with finite mean cycle
length.  We show that every other policy in SSZ's class earns
zero relative revenue, so this restriction preserves the optimum.

\subsection{Bounds and Convergence for Policies with Finite Mean Cycle Length}
\label{subsec:finite-bounds}

SSZ's class \(\PiNext\) consists of deterministic stationary policies
for which the expected time to the next action other than \textsf{wait}
is finite from every reachable state~\cite{sapirshtein2015full}.
Let \(\PiCycle\) be the subset with finite mean cycle length.
The expectation \(\E_\pi^{\mathrm{fresh}}\) starts just after
\textsf{adopt}, before the first block is found.  Thus
\[
 \PiCycle:=\left\{\pi\in\PiNext:
    \E_\pi^{\mathrm{fresh}}[\tau_{\mathsf{adopt}}]<\infty\right\}.
\]

Consider a policy in \(\PiCycle\).  At any boundary state reached with
positive probability, the mean remaining time to \textsf{adopt} must
be finite.  Otherwise the mean length of the entire cycle would be
infinite.  By \cref{cor:cycle-bound}, \(U_\rho\) bounds the
expected reward from that state through the next \textsf{adopt}.

Fix \(0<p<1/2\) and \(\gamma\in[0,1]\).  For each policy in \(\PiCycle\),
divide the expected transformed reward in one cycle by the mean
cycle length.  The optimal average reward per decision is
\[
  v_\rho^\infty
  :=\sup_{\pi\in\PiCycle}
  \frac{\E_\pi^{\mathrm{fresh}}[R_A-\rho(R_A+R_H)]}
       {\E_\pi^{\mathrm{fresh}}[\tau_{\mathsf{adopt}}]}.
\]
Both finite models force \textsf{adopt} at the boundary.  The lower
model pays the usual reward and has value \(v_{\rho,T}^{\mathrm L}\).
The upper model pays \(U_\rho\) and has value \(v_{\rho,T}^{\mathrm U}\).
SSZ~\cite{sapirshtein2015full} write \(v_\rho^{T*}\), \(v_\rho^*\), and \(u_\rho^{T*}\)
for the lower, infinite-state, and upper values, respectively.

All three values are optimal average rewards per decision.
\(U_\rho(s)\) bounds the remaining total reward, and \(\rho\) is a candidate revenue
share.  Forcing \textsf{adopt} can shorten a cycle and change the
average.  Dividing the expected cycle reward by the finite, positive
mean cycle length preserves its sign.

If the lower model has a nonnegative value, some policy in
\(\PiCycle\) earns at least \(\rho\).  If the upper model has a
nonpositive value, no policy in \(\PiCycle\) earns more than \(\rho\).
The upper bound on relative revenue does not require
\mbox{\(v_{\rho,T}^{\mathrm U}\ge v_\rho^\infty\)}.

\begin{theorem}[Finite-model bounds and convergence]
\label{thm:finite-cert}
Fix \(0<p<1/2\).  For every integer \(T\ge1\) and every
\(\rho,\gamma\in[0,1]\),
\begin{gather}
 v_{\rho,T}^{\mathrm L}\le v_\rho^\infty, \label{eq:lower}\\[.5ex]
 v_{\rho,T}^{\mathrm U}\le0 \Longrightarrow \REV(\pi)\le\rho\enspace\text{for every }\pi\in\PiCycle, \label{eq:upper-sign}\\[.5ex]
 0\le v_{\rho,T}^{\mathrm U}-v_{\rho,T}^{\mathrm L}\le B_T. \label{eq:finite-gap}
\end{gather}
Here \(B_T=B_T(p)\) bounds the gap between the optimal average
rewards per decision in the two finite models.  It is independent
of \(\rho\) and \(\gamma\).  For fixed \(p\), as \(T\to\infty\),
\[
  B_T=O\!\left(T[4p(1-p)]^T\right).
\]
For fixed \(\rho,\gamma\in[0,1]\), the limits as \(T\to\infty\) are
\[
  v_{\rho,T}^{\mathrm L}\longrightarrow v_\rho^\infty,
  \qquad
  v_{\rho,T}^{\mathrm U}\longrightarrow v_\rho^\infty.
\]
\end{theorem}

\begin{proofsketch}
\emph{Finite guarantees.}
Every policy in the lower model is feasible in the infinite-state model,
which gives \cref{eq:lower}.  For the upper bound, suppose that a policy
in \(\PiCycle\) earns more than \(\rho\).  Its expected transformed
reward per cycle is positive.  Follow the policy until it adopts
or first reaches the boundary.  By \cref{eq:continuation-bound},
replacing the remaining reward by \(U_\rho\) at the boundary cannot
decrease the expected cycle reward.  It therefore remains positive
in the upper model.  Hence \(v_{\rho,T}^{\mathrm U}>0\), which proves
\cref{eq:upper-sign}.

\emph{Uniform gap.}
The number of blocks each side finds bounds the length of its
branch, regardless of which blocks it publishes.  Random-walk tail
bounds control the probability of reaching the boundary and the
deficit there.  These bounds and the linear growth of \(U_\rho\)
give \cref{eq:finite-gap}.

\emph{Convergence.}
Choose a policy in \(\PiCycle\) whose average reward is arbitrarily
close to \(v_\rho^\infty\).  Force it to select \textsf{adopt} if it
reaches the boundary.  As \(T\) grows, the expected cycle reward and
mean cycle length approach their original values.  Their ratio
therefore converges as well.  This proves
\(v_{\rho,T}^{\mathrm L}\to v_\rho^\infty\).  Since the gap tends
to zero, \(v_{\rho,T}^{\mathrm U}\) has the same limit.
\Cref{app:gap} gives the formula for \(B_T\) and the full argument.
\end{proofsketch}

\microtypesetup{expansion=true}
\subsection{Extending the Bounds to the Original Policy Class}
\label{subsec:policy-classes}

\Cref{thm:finite-cert} gives revenue bounds for policies in
\(\PiCycle\).  The only policies in SSZ's class
\(\PiNext\)~\cite{sapirshtein2015full} left to consider are those
with infinite mean cycle length.
\[
  \PiNext\setminus\PiCycle
  =\left\{\pi\in\PiNext:
    \E_\pi^{\mathrm{fresh}}[\tau_{\mathsf{adopt}}]=\infty\right\}.
\]
\begin{proposition}[The two policy classes have the same optimal revenue]
\label{prop:bridge}
Restricting to policies with finite mean cycle length does not change the
optimal revenue:
\[
  \sup_{\pi\in\PiNext}\REV(\pi)
  =\sup_{\pi\in\PiCycle}\REV(\pi).
\]
Every \(\pi\in\PiNext\) selects \textsf{adopt} with probability one from
every reachable state.  Any such policy with infinite mean cycle
length has~\mbox{\(\REV(\pi)=0\)}.
\end{proposition}

\begin{proofsketch}
Count all blocks found after a reset, whether published or not.
The number of honest blocks minus the number of attacker blocks
is the \emph{raw honest lead}.  Let \(\kappa_0\) be the last time
this lead is nonpositive in an infinite sequence of discoveries.
Set \(\kappa_0=0\) if the lead is always positive.  Since \(p<q\),
\(\E[\kappa_0]<\infty\).

Until \textsf{adopt}, advancing the common tip removes at least as
many attacker blocks as honest blocks.  Thus \(h-a\) is at least
the raw honest lead.  After \(\kappa_0\), the attacker is behind
and must wait or adopt.  Under SSZ's finite mean condition, the
probability of waiting forever is zero.

Let \(R_A\) and \(R_H\) count accepted attacker and honest blocks in
the cycle.  The attacker can earn a reward only while \(a\ge h\).
After \(\kappa_0\), each wait adds one to \(a+h\), and the attacker
remains behind.  Only the final \textsf{adopt} credits honest blocks.  These observations give
\[
  R_A\le \kappa_0+1,\qquad
  \tau_{\mathsf{adopt}}\le \kappa_0+2R_H.
\]
If the mean cycle length is infinite, these bounds give
\(\E[R_A]<\infty\) and \(\E[R_H]=\infty\).  Apply the strong law
across cycles to \(R_A\) and \(\min\{R_H,M\}\) and let \(M\to\infty\).
The attacker's cumulative share tends to zero at cycle endpoints.
Its lower limit over all decisions is therefore zero.  Honest mining
earns \(p>0\) with finite mean cycle length, so restricting the
policies to \(\PiCycle\) preserves the optimum.
\Cref{app:bridge} gives the proof.
\end{proofsketch}

For the optimal relative revenue, write
\[
  \REV^*(p,\gamma):=\sup_{\pi\in\PiNext}\REV(\pi).
\]
Together, \cref{thm:finite-cert,prop:bridge} turn two finite
sign checks into bounds on this value.

\begin{corollary}[Certified revenue interval]
\label{cor:revenue-bracket}
Fix \(0<p<1/2\), \(\gamma\in[0,1]\), and an integer \(T\ge1\).  Let
\(0\le\rho_{\mathrm L}\le\rho_{\mathrm U}\le1\).  Suppose
\(v_{\rho_{\mathrm L},T}^{\mathrm L}\ge0\) and
\(v_{\rho_{\mathrm U},T}^{\mathrm U}\le0\).  Then
\[
  \rho_{\mathrm L}\le \REV^*(p,\gamma)\le\rho_{\mathrm U}.
\]
\end{corollary}

\microtypesetup{expansion=false}

\section{Existence and Structure of Optimal Policies}
\label{sec:structure}

The bounds in \cref{sec:convergence} leave open whether any
policy attains the supremum.  We show that a deterministic stationary
policy does.  For this policy, we bound how far behind the attacker
can be and still wait.  We also show that optimal policies need
not be unique and discuss why a simple closed form remains difficult to find.

\subsection{Existence and Nonuniqueness}
\label{subsec:stationary-attainment}

\begin{theorem}[Existence of an optimal stationary policy]
\label{thm:stationary-attainment}
Fix \(0<p<1/2\) and \(\gamma\in[0,1]\).  There is a deterministic
stationary policy \(\pi^*\in\PiCycle\) such that
\[
  \REV(\pi^*)=\REV^*(p,\gamma).
\]
When the attacker is behind, \(\pi^*\) selects \textsf{wait} only if
\[
  h-a\le K_0+K_1\log(1+h),
\]
where \(K_0,K_1>0\) depend only on \(p\) and \(\gamma\).
\end{theorem}

\begin{proofsketch}
For \(\rho\in(0,1)\), consider policies with finite mean time to
the next \textsf{adopt}.  Their expected transformed reward through
that action is at most \(U_\rho\).  At each state, maximize the
expected sum of immediate and optimal future rewards as in
\cref{lem:bellman-limit}.  Prefer \textsf{adopt} among maximizers.

If this policy waits while behind, \cref{eq:stationary-threshold}
gives a lower bound on \(h\) that grows exponentially with the
deficit.  Taking logarithms gives the stated bound.

In an infinite sequence of block discoveries, the raw honest
lead grows linearly in expectation.  Whenever the policy continues
the cycle, this lead is at most \(h-a\) and thus satisfies the same
logarithmic bound.  In \cref{lem:maximizer-tail}, a Chernoff bound
gives an exponential tail for the cycle length and hence a finite
mean.

By \cref{lem:unique-root}, the optimal expected transformed reward
per cycle is zero at a unique \(\rho\).  At this value, the policy
earns \(\rho\), and no policy in \(\PiCycle\) earns more.
\Cref{prop:bridge} extends this result to \(\PiNext\).
\Cref{app:stationary-attainment} gives the proof.
\end{proofsketch}

Different publication rules can attain the same optimum, as the following
example shows.
\begin{lemma}[Nonuniqueness]
\label{lem:nonunique-optimal}
An optimal deterministic stationary policy need not be unique.
\end{lemma}

\begin{proof}
Fix \(p=1/3\) and \(\gamma=1\).  Consider two policies that adopt
when behind and never override.  Policy \(\pi_{\mathrm{early}}\)
selects \textsf{match} when \(f=\mathsf{relevant}\) and \(a\ge h\ge1\).
Policy \(\pi_{\mathrm{tie}}\) also requires \(a=h\), as in
\cite[eq.~(7)]{sapirshtein2016optimal}.  Both wait otherwise.
After two attacker blocks followed by one honest block, both policies
reach \((2,1,\mathsf{relevant})\) with probability \(2/27\).
The first policy matches here and the second waits.

After \(n\) discoveries, let \(A_n,H_n\) count attacker and honest
blocks found, \(a_n,h_n\) be the branch lengths, and \(C_n\) count
accepted attacker blocks.
When \(\gamma=1\), an honest block that resolves a public race
credits \(h\) attacker blocks and leaves \((a-h,1,\mathsf{relevant})\).
For either policy, the transitions preserve
\[
  C_n+a_n=A_n,\qquad C_n+h_n=H_n.
\]
Every tie reached before \textsf{adopt} is relevant and triggers
\textsf{match}.  The attacker first falls behind at \((a,h)=(0,1)\).
Under either policy, the cycle ends at discovery \(N\), when the raw
honest lead first reaches one.  The accepted rewards are \(R_A=A_N\) and
\(R_H=1\).

The raw honest lead has drift \(1/3\).  We stop at the earlier
of the first lead of one and discovery \(n\), that is, at
\(N\wedge n=\min\{N,n\}\).  Bounded stopping gives
\(\E[N\wedge n]/3=\E[H_{N\wedge n}-A_{N\wedge n}]\le1\).
Thus \(\E[N]\le3\), and Wald's identity gives \(\E[N]=3\).
Since~\mbox{\(N=2A_N+1\)},
\[
\begin{gathered}
\E[R_A]=\E[R_H]=1,\\
  \REV(\pi_{\mathrm{early}})=\REV(\pi_{\mathrm{tie}})=\frac12.
\end{gathered}
\]
Finite mean cycle length gives finite mean remaining time from every
reachable state, so both policies belong to \(\PiCycle\).
Both attain SSZ's upper bound \(p/(1-p)=1/2\)~\cite[Proposition~1]{sapirshtein2016optimal}, so both
are optimal.
\end{proof}

\subsection{Why a Simple Closed Form Remains Difficult}
\label{subsec:closed-form}

The logarithmic bound in \cref{thm:stationary-attainment} does not
locate the exact switch between \textsf{wait} and \textsf{adopt}.

Even in a simpler model, the decision depends on two quantities.
Suppose the attacker can only \textsf{adopt} or \textsf{wait} while
tied or behind and selects \textsf{override} as soon as it leads by
one block.  The deficit affects the probability of catching up.
The chain height affects the reward for doing so.  Two states
with the same deficit can therefore call for different decisions.

Both quantities enter the Bellman equation in the original model.
Fix \(\gamma=0\) and set \(\rho=\REV^*(p,0)\).
As in \cref{app:stationary-attainment}, \(F_\rho\) is the optimal
expected transformed reward through the next \textsf{adopt} over
policies with finite mean time to adoption.  Since no honest miner
follows the attacker in a tie, \textsf{match} and \textsf{wait} have
equal value whenever both are feasible.  We omit \(f\).

For \(d=h-a\ge0\), immediate adoption gives \(-\rho h\).
The gain over immediate adoption is \(J_d(h)=F_\rho(h-d,h)+\rho h\).
When \(d>0\), the only feasible actions are \textsf{adopt} and
\textsf{wait}.  The Bellman equation gives
\[
  J_d(h)=\max\bigl\{
    \underbrace{0}_{\textsf{adopt}},\
    \underbrace{pJ_{d-1}(h)+q\bigl[J_{d+1}(h+1)-\rho\bigr]}_{\textsf{wait}}
  \bigr\}.
\]
An attacker block reduces the deficit by one and leaves \(h\) unchanged.
At \(d=1\), this leads to a tie.  An honest block increases both \(d\)
and \(h\) by one, so adopting after that block costs an additional
\(\rho\).  Waiting is strictly better exactly when \(J_d(h)>0\).
If \(J_d(h)=0\), waiting cannot improve on adoption.

A similar difficulty arises in the Chow--Robbins game, a classical
optimal stopping problem~\cite{chow1965sn}.  After each toss of
a fair coin, the player can stop and receive the fraction of heads
so far, or toss again in the hope of increasing that fraction.
The optimal stopping rule depends on both the difference between
the numbers of heads and tails and the total number of tosses.
This moving stopping boundary has been studied using discrete
analysis and rigorous computer bounds~\cite{haggstrom2013rigorous,elton2025exact}.

In the restricted mining problem, the corresponding quantities
are the deficit and the chain height.  The probabilities and
rewards differ, so the analogy alone gives no reduction or
complexity lower bound.

\section{Numerical Certificates and Revenue Comparison}
\label{sec:numerics}

We can certify bounds on optimal revenue without a closed-form
solution.  We compare the resulting intervals with the values
reported by SSZ~\cite{sapirshtein2015full}.

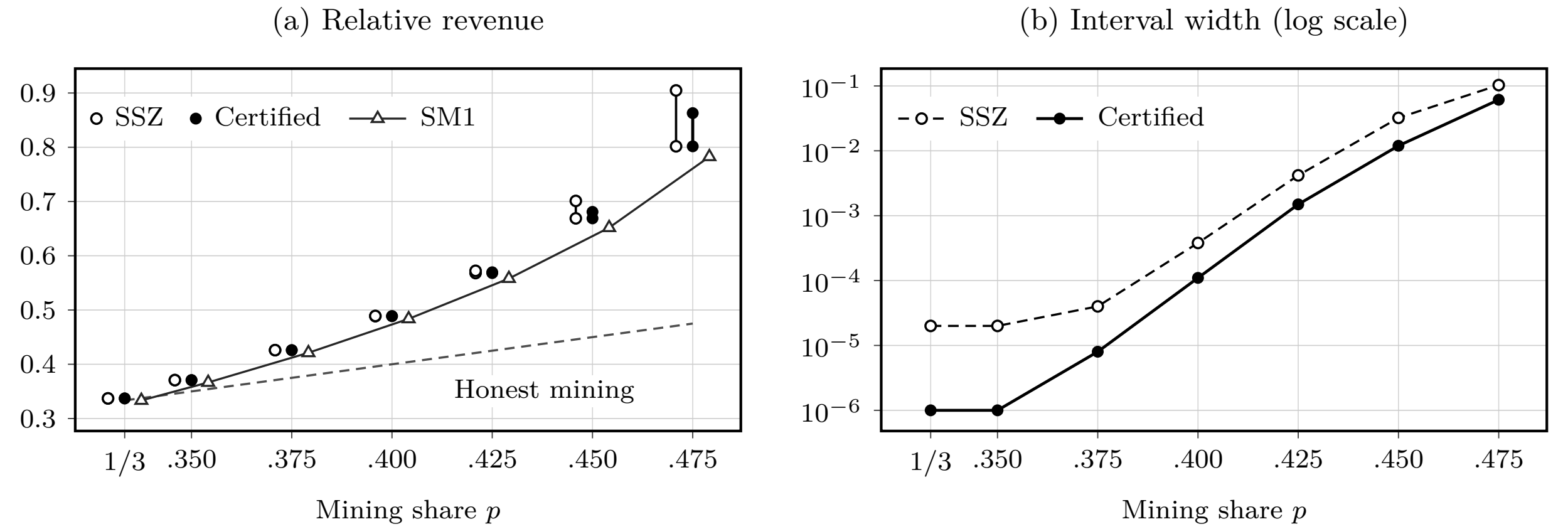
\begin{figure*}[!t]
\centering
\begin{tikzpicture}
\begin{groupplot}[
  group style={group size=2 by 1,horizontal sep=1.48cm},
  scale only axis,
  width=.425\linewidth, height=3.82cm,
  axis lines*=box, tick pos=left,
  axis line style={line width=.8pt,black},
  ymajorgrids=true, xmajorgrids=true,
  major grid style={line width=.3pt},
  x grid style={black!17}, y grid style={black!20},
  tick style={line width=.35pt,black!75},
  tick align=outside, major tick length=2.2pt, minor tick num=0,
  tick label style={font=\footnotesize},
  title style={font=\small}, label style={font=\footnotesize},
  xmin=.321, xmax=.487,
  xtick={.3333333333,.35,.375,.40,.425,.45,.475},
  xticklabels={\(1/3\),.350,.375,.400,.425,.450,.475},
  xlabel={Mining share \(p\)},
  ssz/.style={black,mark=*,mark size=1.57pt,
      mark options={solid,fill=white,line width=.65pt}},
  cert/.style={black,mark=*,mark size=1.59pt,
      mark options={solid,fill=black,line width=.38pt}},
]
\nextgroupplot[
  title={(a) Relative revenue},
  ymin=.277, ymax=.945,
  ytick={.3,.4,...,.9},
  legend columns=3, legend cell align=left,
  legend style={at={(.018,.862)},anchor=west,
    font=\footnotesize,draw=none,fill=white,
    row sep=1.8pt,column sep=2pt,inner sep=1pt,
    /tikz/every even column/.append style={column sep=6pt}},
]
\addplot[black!70,line width=.65pt,mark=none,forget plot,dash pattern=on 3pt off 2pt]
  table[x=alpha,y=alpha] {figures/comparison-data.csv};
\addplot[only marks,ssz,xshift=-5pt,error bars/.cd,y dir=plus,y explicit,
  error mark=none,error bar style={line width=.7pt}]
  table[x=alpha,y=published_lower,
    y error expr=\thisrow{published_upper}-\thisrow{published_lower}]
    {figures/comparison-data.csv};
\addlegendentry{SSZ}
\addplot[only marks,ssz,xshift=-5pt,forget plot]
  table[x=alpha,y=published_upper] {figures/comparison-data.csv};
\addplot[only marks,cert,error bars/.cd,y dir=plus,y explicit,
  error mark=none,error bar style={line width=.9pt}]
  table[x=alpha,y=corrected_lower,
    y error expr=\thisrow{corrected_upper}-\thisrow{corrected_lower}]
    {figures/comparison-data.csv};
\addlegendentry{Certified}
\addplot[only marks,cert,forget plot]
  table[x=alpha,y=corrected_upper] {figures/comparison-data.csv};
\addplot[black!85,xshift=5pt,line width=.62pt,mark=triangle*,
  mark size=2.06pt,mark options={fill=white,solid,line width=.62pt}]
  table[x=alpha,y=sm1] {figures/comparison-data.csv};
\addlegendentry{SM1}
\node[font=\footnotesize,anchor=center,inner sep=1.2pt,fill=white]
  at (axis cs:.438,.35) {Honest mining};
\nextgroupplot[
  title={(b) Interval width (log scale)},
  legend columns=2, legend cell align=left,
  legend style={at={(.018,.862)},anchor=west,
    font=\footnotesize,draw=none,fill=white,
    row sep=1.8pt,column sep=2pt,inner sep=1pt,
    /tikz/every even column/.append style={column sep=6pt}},
  legend image code/.code={\draw[mark repeat=2,mark phase=2,#1]
      plot coordinates {(0pt,0pt) (7pt,0pt) (14pt,0pt)};},
  ymode=log, ymin=4.8e-7, ymax=1.85e-1,
  ytick={1e-6,1e-5,1e-4,1e-3,1e-2,1e-1},
  minor tick length=0pt, minor tick style={draw=none},
]
\addplot[ssz,dash pattern=on 3.2pt off 2pt,line width=.65pt]
  table[x=alpha,y=published_gap] {figures/comparison-data.csv};
\addlegendentry{SSZ}
\addplot[cert,line width=.88pt]
  table[x=alpha,y=corrected_width] {figures/comparison-data.csv};
\addlegendentry{Certified}
\end{groupplot}
\end{tikzpicture}
\caption{Revenue bounds for \(T=95\) and \(\gamma=0\).  Panel (a) compares
SSZ's bounds~\cite[Table~2]{sapirshtein2015full}, our certified bounds,
and the revenue of Eyal and Sirer's strategy (SM1)~\cite{eyal2014majority}.
Narrow intervals appear as points.  SSZ's lower bounds are policy
revenues in the forced-\textsf{adopt} model.}
\label{fig:numerical-comparison}
\end{figure*}

\subsection{Bellman Certificates}
\label{subsec:bellman-certificates}

A certificate is a set of values that lets us verify a bound
independently of the solver.  By \cref{cor:revenue-bracket}, we
need to check the sign of the optimal average reward at each
endpoint of a proposed revenue interval.  At the lower endpoint,
one policy with a nonnegative average reward in the lower model
suffices.  At the upper endpoint, we must show that no policy
has a positive average reward in the upper model.

Fix either finite model and a candidate revenue level \(\rho\).
Let \(g_\rho(s,u)\) be the expected one-step transformed reward
for state \(s\) and action \(u\).  Each certificate includes a
bias vector \(b\), also called a potential, that assigns a value to
each state.  The Bellman residual \(\Delta_{\rho,b}(s,u)\) is
the sum of \(g_\rho(s,u)\) and the expected change in \(b\).
\begin{align*}
 P_u b(s)&:=\E[b(S')\mid s,u],\\
 \Delta_{\rho,b}(s,u)&:=g_\rho(s,u)+P_ub(s)-b(s).
\end{align*}
Along a sample path, the changes in \(b\) telescope.  Since \(b\)
is bounded, these changes do not affect the long-run average reward.

The proof of \cref{thm:supersolution} uses the opposite sign for
the residual and stops at \textsf{adopt}.  Here \(P_u b(s)\) for
\textsf{adopt} is the expected bias at the start of the next cycle.

Let \(S_t\) be the state just before decision \(t\).  The reward
is \(w_t=w_\rho(r_t)\) except at the upper model's boundary,
where \(w_t=U_\rho(S_t)\).  Its average over \(n\) decisions is
\[
  \bar w_n:=\frac{1}{n}\sum_{t=0}^{n-1}w_t.
\]
In each state, we check the residual for one policy's action
for the lower bound and for all feasible actions for the upper bound.

\begin{proposition}[Bellman sign certificates]
\label{prop:finite-certificates}
For either finite model, the following hold with probability one from every
starting state.
\begin{enumerate}[label=(\alph*),before=\raggedright]
  \item \emph{Lower certificate.}  Suppose a deterministic stationary policy \(\pi\) and a vector \(b\)
  satisfy \(\Delta_{\rho,b}(s,\pi(s))\ge0\) for all states \(s\).
  Then~under~\(\pi\),
  \[
    \liminf_{n\to\infty}\bar w_n\ge0.
  \]
  \item \emph{Upper certificate.}  Suppose a vector \(b\) satisfies \(\Delta_{\rho,b}(s,u)\le0\) for every
  feasible state--action pair \((s,u)\).  Then under every feasible policy,
  \[
    \limsup_{n\to\infty}\bar w_n\le0.
  \]
  This includes randomized and history-dependent policies.
\end{enumerate}
\end{proposition}

\begin{proofsketch}
Each realized reward equals the residual plus \(b(S_t)-b(S_{t+1})\) and a
martingale difference.  The bias terms telescope.  After division
by \(n\), the net change in bias and the sum of martingale differences
both tend to zero almost surely.  The signs of the residuals give
the two bounds.  \Cref{app:finite-certificates} gives the proof.
\end{proofsketch}

For \(T=95\), we use floating-point policy iteration and a sparse
linear solver to find candidate bias vectors.  An independent checker
recomputes the transitions and rewards and verifies the Bellman
inequalities using exact fractions.\footnote{The author used OpenAI Codex to revise the text and help write code for the numerical checks.}

\begin{table}[!b]
\centering
\small
\setlength{\tabcolsep}{3.3pt}
\renewcommand{\arraystretch}{1.15}
\caption{Reported and certified relative revenue, \(T=95,\gamma=0\).}
\label{tab:seven}
\begin{tabular*}{\linewidth}{@{\extracolsep{\fill}}r rr rr r@{}}\toprule
 & \multicolumn{2}{c}{SSZ~\cite[Table~2]{sapirshtein2015full}} & \multicolumn{3}{c}{Certified}\\
\cmidrule(lr){2-3}\cmidrule(lr){4-6}
\(p\)& Lower & Upper & Lower & Upper & Width\\\midrule
\(1/3\)&.33705&.33707&.337050&.337051&.000001\\
.350&.37077&.37079&.370773&.370774&.000001\\
.375&.42600&.42604&.426002&.426010&.000008\\
.400&.48866&.48904&.488662&.488772&.000110\\
.425&.56808&.57226&.568087&.569582&.001495\\
.450&.66891&.70109&.668913&.680872&.011959\\
.475&.80172&.90476&.801726&.862938&.061212\\\bottomrule
\end{tabular*}
\end{table}

\subsection{Revenue Intervals and Comparison with Prior Results}
\label{subsec:corrected-intervals}

The sample averages are uniformly bounded in each finite model.
By Fatou's lemma, the inequalities in \cref{prop:finite-certificates}
also hold for \(\E[\bar w_n]\).  \Cref{cor:revenue-bracket} turns
the two sign checks into a revenue interval.

\Cref{tab:seven,fig:numerical-comparison} compare our intervals with
the policy revenues and upper bounds in Table~2 of SSZ's extended
version~\cite{sapirshtein2015full} for \(T=95\) and \(\gamma=0\).
At every mining share shown, SSZ's upper bound remains valid and
ours is tighter.

At the mining shares shown up to \(p=0.4\), the policies reported
by SSZ still earn more than SM1.  The upper bound drops most at
\(p=0.45\) and \(p=0.475\), by \(0.020218\) and \(0.041822\),
respectively.

\Cref{fig:numerical-comparison}(b) shows the width of each revenue
interval.  The policy-independent bound \(B_T\) in \cref{thm:finite-cert} limits the
gap between the two optimal average rewards.  At a fixed \(T\),
the intervals widen and \(B_T\) becomes looser near \(p=1/2\).

At \(p=1/3\) and \(T=95\), the same Bellman checks give
\([0.391833,0.391834]\) for \(\gamma=1/2\).
For \(\gamma=1\), the certified interval \([0.499999,0.500001]\)
contains the exact value \(1/2\) from the proof of
\cref{lem:nonunique-optimal}.
\microtypesetup{expansion=true}

\subsection{Selfish Mining under Different Tie-Breaking Rules}
\label{sec:downstream}
Under Nakamoto consensus, a miner with \(33\%\) of the mining
power can earn more than \(33\%\) of the rewards even if no honest
miner follows its branch in a tie (\(\gamma=0\)).  Table~II in Zhang
and Preneel~\cite{zhang2019common} gives \(33.33\%\) as the mining
share needed to outperform honest mining.  We obtain \(32.94\%\),
\(0.39\) percentage points lower.

We also test Nakamoto consensus at \(\gamma=1/2\) and \(\gamma=1\),
along with two other rules.  With uniform tie breaking, honest miners
independently pick either branch with equal probability.  With
deterministic tie breaking, they all choose the same branch.
Our profitability thresholds agree with theirs after rounding in all four cases.

Zhang and Preneel also bound chain quality.  The attacker earns
the rest, so both intervals have the same width.  At \(T=160\),
they report a gap below \(0.004\) percentage points for all
inputs~\cite[Sec.~IV-C]{zhang2019common}.

Our bounds meet this target at every mining share tested up to
\(40\%\).  At \(45\%\), all five gaps exceed it even with the
original formula in the released code~\cite{zhang2019commoncode}.
\Cref{tab:zp} shows that the gaps are \(3.4\) to \(10.9\) times
as wide after the correction.

\begin{table}[!ht]
\centering\small
\caption{Gap between revenue bounds at \(p=0.45\) and \(T=160\).}
\label{tab:zp}
\setlength{\tabcolsep}{3pt}
\renewcommand{\arraystretch}{1.14}
\begin{tabular*}{\linewidth}{@{\extracolsep{\fill}}lccr@{}}
\toprule
& \multicolumn{2}{c}{Gap (percentage points)} & \\
\cmidrule(lr){2-3}
Tie rule & Released code & Ours & Ratio\\
\midrule
\(\gamma=0\) & .0994 & .3364 & \(3.38\times\)\\
\(\gamma=1/2\) & .0295 & .1961 & \(6.65\times\)\\
\(\gamma=1\) & .0224 & .2441 & \(10.88\times\)\\
\addlinespace[2pt]
Uniform & .0302 & .1698 & \(5.63\times\)\\
Deterministic & .0309 & .1868 & \(6.05\times\)\\
\bottomrule
\end{tabular*}
\end{table}

We divide our gap by the gap from the released code before rounding.
At \(45\%\), the attacker earns less under Nakamoto consensus
than under either alternative when \(\gamma=0\) or \(1/2\), and more
when \(\gamma=1\).  The two alternatives have overlapping revenue
intervals, so we cannot rank them.  \Cref{app:chain-quality} gives
the calculations.

\section{Conclusion}
\label{sec:conclusion}

We correct the boundary reward used by \mbox{Sapirshtein} et al.~\cite{sapirshtein2015full}
and prove convergence of the finite models.  The resulting bounds on
optimal revenue apply to their original policy class.  In every case
we reexamined, their reported upper bound remains valid and ours is
tighter.  We also prove that a deterministic stationary policy attains
the optimum.  Finding a simple description of such a policy remains open.

\section*{Acknowledgment}
This work was supported by ShardLab.

\bibliographystyle{IEEEtran}
\bibliography{references}
\appendices
\crefalias{section}{appendix}

\section{Counterexample Calculations}
\label{app:counterexamples}

This appendix gives calculations for both counterexamples in
\cref{prop:counterexamples}.  It also checks the \(h>a\) branch at the
\(T=95\) boundary used in SSZ's extended version~\cite{sapirshtein2015full}.

\subsection{\texorpdfstring{An \(h>a\) counterexample at \((8,9)\)}{An h > a counterexample at (8,9)}}
\label{app:counterexample-high}

Let \(p=1/4\), \(q=3/4\), \(\rho=0\), and \((a,h)=(8,9)\).  Recall that
\(d=h-a\).  An attacker block moves \(d\) one step down, and an honest block
moves it one step up.  Select \textsf{wait} for \(d\in\{0,1,2\}\),
\textsf{override} at \(d=-1\), and \textsf{adopt} at \(d=3\).

The attacker succeeds if the deficit reaches \(-1\) before \(3\).
Let \(O\) denote this event and let \(s_d=\Prb_d(O)\) be its
probability starting at deficit \(d\).  The attacker selects
\textsf{override} on success and \textsf{adopt} otherwise.
Conditioning on who finds the next block gives three equations.
\[
\begin{gathered}
s_{-1}=1,\qquad s_3=0,\\
  s_d=\frac14s_{d-1}+\frac34s_{d+1}
  \quad(d=0,1,2).
\end{gathered}
\]
Solving them gives
\[
  s_0=\frac{13}{40},\qquad s_1=\frac1{10},\qquad s_2=\frac1{40}.
\]
Let \(N_H\) count the additional honest blocks found before stopping.
To count them only on successful paths, let \(\ind_O\) equal \(1\)
on \(O\) and \(0\) otherwise.  Define
\[
  g_d=\E_d[N_H\,\ind_O].
\]
When \(s_d>0\), we have \(g_d=s_d\E_d[N_H\mid O]\).  An honest
block increases the deficit to \(d+1\).  We count this block only
if the attacker subsequently succeeds, with probability
\(s_{d+1}\).  Thus
\[
\begin{alignedat}{2}
 &g_{-1}&&=g_3=0,\\
 &g_d&&=\frac14g_{d-1}+\frac34\bigl(g_{d+1}+s_{d+1}\bigr).
\end{alignedat}
\]
Substitution gives \(g_1=3/50\).  We start at \(d=1\), so
\[
  \Prb_1(O)=s_1=\frac1{10},
  \qquad
  \E_1[N_H\mid O]=\frac{g_1}{s_1}=\frac35.
\]
When \(O\) occurs, the attacker publishes \(h+1=10+N_H\) blocks.
The expected reward through the stopping action is
\[
  \Prb_1(O)\left(10+\E_1[N_H\mid O]\right)
  =\frac1{10}\left(10+\frac35\right)
  =\frac{53}{50}.
\]
For the stated formula, \(x=p/q=1/3\), \(\delta=q-p=1/2\), and \(d=1\).
It gives
\[
  \widehat U_0(8,9)
  =\frac13\left(\frac{pq}{\delta^2}+\frac d\delta\right)
  =\frac13\left(\frac34+2\right)
  =\frac{11}{12}.
\]
The excess is \(43/300\) for every \(\gamma\), since the policy never
starts a public race.  To reach \((8,9)\), select \textsf{wait} along
the path of eight attacker blocks followed by nine honest blocks.
This path has probability \(p^8q^9>0\).  All preceding states have
\(h<9\), whereas \(h\ge9\) from \((8,9)\) until stopping.  Thus one
stationary policy suffices.  Select \textsf{adopt} elsewhere.
From any waiting state after reaching \((8,9)\), three consecutive
honest blocks suffice to end the wait.  Such a run occurs with probability
\(q^3>0\) in each disjoint group of three discoveries, so the mean
waiting time is finite.

\subsection{\texorpdfstring{An \(a\ge h\) counterexample at \((2,2,\mathsf{relevant})\)}{An a ≥ h counterexample at (2,2,relevant)}}
\label{app:counterexample-low}

For the parameters
\[
\begin{gathered}
p=\frac1{10},\quad q=\frac9{10},\quad
  \gamma=1,\quad \rho=0,\\
  (a,h,f)=(2,2,\mathsf{relevant}),
\end{gathered}
\]
consider the stationary policy in \cref{tab:counterexample-low-policy}.
We write \(\mathsf I\), \(\mathsf R\), and \(\mathsf A\) for irrelevant,
relevant, and active.  Starting from \((2,2,\mathsf R)\), we count
rewards through the first \textsf{adopt} or the first
\textsf{override} with \(a=h+1\), whichever comes first.
The table lists the 14 possible decision states up to that point.
We give the path to the tie below and select \textsf{adopt}
at all remaining states.

To see how we obtain the 14 states, start at \((2,2,\mathsf R)\).
The policy selects \textsf{match} and starts a public race.
The next state depends on who finds the next block.
\[
\begin{array}{ccc}
\text{next block} & \text{blocks accepted now} & \text{next state}\\
\hline
\text{attacker }(p) & 0 & (3,2,\mathsf A)\\
\text{honest }(q) & \text{two attacker blocks} & (0,1,\mathsf R)
\end{array}
\]
If an honest miner finds the next block, it extends the attacker's
branch because \(\gamma=1\).  The common chain gains two attacker
blocks.  The new honest block starts the public branch, giving state
\((0,1,\mathsf R)\).  Repeating this step gives all 14 states.

\begin{table}[H]
\centering
\caption{The 14-state policy used for the \(a\ge h\) counterexample.}
\label{tab:counterexample-low-policy}
\small
\renewcommand{\arraystretch}{1.13}
\setlength{\tabcolsep}{2.5pt}
\begin{tabular*}{\linewidth}{@{\extracolsep{\fill}}lllll@{}}
\toprule
\multicolumn{4}{@{}l}{Current states \((a,h,f)\)} & Action chosen\\
\midrule
\((0,1,\mathsf R)\) & \((1,1,\mathsf I)\) & \((2,0,\mathsf I)\) &
  \((2,1,\mathsf I)\) & \textsf{wait}\\
\((2,1,\mathsf R)\) & \((3,2,\mathsf A)\) & & & \\
\midrule[.3pt]
\((1,1,\mathsf R)\) & \((2,2,\mathsf R)\) & & & \textsf{match}\\
\midrule[.3pt]
\((2,1,\mathsf A)\) & \((3,0,\mathsf I)\) & \((3,1,\mathsf I)\) &
  \((4,2,\mathsf A)\) & \textsf{override}\\
\midrule[.3pt]
\((0,2,\mathsf R)\) & \((1,2,\mathsf R)\) & & & \textsf{adopt}\\
\bottomrule
\end{tabular*}
\end{table}

Under the policy in \cref{tab:counterexample-low-policy}, let
\(G_s\) be the expected number of attacker blocks accepted from
state \(s\) through the stopping action.  Since \(\rho=0\),
\(G_s\) is also the expected transformed reward.  We write
\[
  V_{ah}^{f}:=G_{(a,h,f)},
  \qquad f\in\{\mathsf I,\mathsf R,\mathsf A\}.
\]
The same \textsf{wait} transitions apply at \((2,1,\mathsf I)\)
and \((2,1,\mathsf R)\), so set
\[
  V_{21}:=V_{21}^{\mathsf I}=V_{21}^{\mathsf R}.
\]
Two \textsf{adopt} states have value zero.  The stopping
\textsf{override} at \((2,1,\mathsf A)\) pays two blocks.
With two states sharing \(V_{21}\), ten unknowns remain.
Constants count attacker blocks accepted immediately.
\[
\begin{aligned}
 V_{01}^{\mathsf R}&=pV_{11}^{\mathsf I},
 &V_{11}^{\mathsf I}&=pV_{21},\\[.5ex]
 V_{11}^{\mathsf R}&=2p+q(1+V_{01}^{\mathsf R}),
 &V_{30}^{\mathsf I}&=1+pV_{30}^{\mathsf I}+qV_{21},\\[.5ex]
 V_{20}^{\mathsf I}&=pV_{30}^{\mathsf I}+qV_{21},
 &V_{31}^{\mathsf I}&=2+pV_{20}^{\mathsf I}+qV_{11}^{\mathsf R},\\[.5ex]
 V_{42}^{\mathsf A}&=3+pV_{20}^{\mathsf I}+qV_{11}^{\mathsf R},
 &V_{32}^{\mathsf A}&=pV_{42}^{\mathsf A}+q(2+V_{11}^{\mathsf R}),\\[.5ex]
 V_{22}^{\mathsf R}&=pV_{32}^{\mathsf A}+q(2+V_{01}^{\mathsf R}),
 &V_{21}&=pV_{31}^{\mathsf I}+qV_{22}^{\mathsf R}.
\end{aligned}
\]
For example, at \((3,0,\mathsf I)\), \textsf{override} pays one block.
An attacker discovery returns the process to the same state, the only
self-loop.  An honest discovery leads to a state with value \(V_{21}\).

\begin{samepage}
We use the first nine equations to express the other values in
terms of \(V_{21}\).  With \(p=1/10\) and \(q=9/10\), we obtain
\[
\begin{aligned}
  V_{31}^{\mathsf I}
    &=\frac{2701}{900}+\frac{1081}{10000}V_{21},
  \\[.85ex]
  V_{22}^{\mathsf R}
    &=\frac{190711}{90000}+\frac{10891}{1000000}V_{21},
\end{aligned}
\]
\end{samepage}
and the last equation becomes
\[
  V_{21}=\frac{1986499}{900000}
  +\frac{206119}{10000000}V_{21}.
\]
Solving this one equation and substituting into \(V_{22}^{\mathsf R}\) gives
\[
\begin{aligned}
  V_{21}&=\frac{198649900}{88144929},
  \\[.85ex]
  V_{22}^{\mathsf R}&=\frac{188943580}{88144929}
  \approx2.143555870.
\end{aligned}
\]
The stated formula has \(\delta=q-p=4/5\), so
\[
  \widehat U_0(2,2)
  =\frac{pq}{\delta^2}+\frac12(a+h)
  =\frac9{64}+2
  =\frac{137}{64}.
\]
The difference is
\[
  V_{22}^{\mathsf R}-\widehat U_0(2,2)
  =\frac{16533847}{5641275456}>0.
\]
Let \(\tau_{\mathrm{stop}}\) be the number of decisions through the stopping
action.  Counting one unit at each decision in the same equations gives
\[
  \E[\tau_{\mathrm{stop}}]
  =\frac{294004639}{88144929}
  \approx3.33547.
\]
If the attacker finds the first block, the first decision state is
\((1,0,\mathsf I)\).  Select \textsf{wait} there.  The table
already selects \textsf{wait} at \((2,0,\mathsf I)\) and
\((2,1,\mathsf R)\).  Two attacker blocks followed by two honest blocks
lead to \((2,2,\mathsf R)\).  This path has probability
\(p^2q^2=81/10000>0\).

\subsection{\texorpdfstring{The \(T=95\) boundary from the extended version}{The T=95 boundary from the extended version}}
\label{app:counterexample-t95}

For \(T=95\), \(p=1/3\), and \(\gamma=0\), SSZ report an upper
bound of \(0.33707\)~\cite[Table~2]{sapirshtein2015full}.
Set \(\rho=33707/100000\) and \(q=2/3\).  From
\((0,1,\mathsf{irrelevant})\), wait through 94 attacker blocks
followed by 94 honest blocks.  This path first reaches the boundary
at \((94,95)\) with no blocks accepted.

All expectations below start at \((94,95)\).  As in
Appendix~\ref{app:counterexample-high}, wait until \(d\) reaches
\(-1\) or \(3\).  Let \(O\) be the event of reaching \(-1\) first,
and let \(N_H\) count the additional honest blocks up to this first
stopping time.  The same recurrences give
\[
  \Prb(O)=\frac15,
  \qquad
  \E[N_H\mid O]=\frac45,
  \qquad
  \E[N_H]=\frac{12}{5}.
\]
On \(O\), the attacker publishes \(96+N_H\) blocks by selecting
\textsf{override}.  Otherwise it adopts \(95+N_H\) honest blocks.
Only \textsf{adopt} ends the cycle.  After \textsf{override}, the
attacker adopts at the next decision.  Neither possible successor,
\((1,0,\mathsf{irrelevant})\) or \((0,1,\mathsf{relevant})\), occurs
on the path to the boundary, so one stationary policy suffices.

\begin{samepage}
After an \textsf{override}, the final \textsf{adopt} credits one
honest block if an honest miner finds the next block.  This adds
\(\Prb(O)q=2/15\) to the expected number of honest blocks.
Over the complete cycle,
\[
\begin{aligned}
 \E[R_A]&=\Prb(O)\bigl(96+\E[N_H\mid O]\bigr)\\
         &=\frac15\left(96+\frac45\right)=\frac{484}{25},\\[1.2ex]
 \E[R_H]&=\E[(95+N_H)\ind_{O^{\mathrm c}}]+\Prb(O)q\\
         &=95\Prb(O^{\mathrm c})+\E[N_H]\\
         &\quad{}-\Prb(O)\E[N_H\mid O]+\Prb(O)q\\
         &=\frac{1956}{25}+\frac{2}{15}=\frac{5878}{75}.
\end{aligned}
\]
\end{samepage}
Counting only through the first action other than \textsf{wait} gives
\[
 (1-\rho)\frac{484}{25}-\rho\frac{1956}{25}
 =-\frac{846127}{62500}=-13.538032.
\]
Including the final \textsf{adopt} gives
\[
\begin{aligned}
 (1-\rho)\E[R_A]-\rho\E[R_H]
   &=-\frac{846127}{62500}-\rho\frac{2}{15}\\[.85ex]
   &=-\frac{10187231}{750000}\\[.35ex]
   &\approx-13.582975.
\end{aligned}
\]

For SSZ's formula, \(x=1/2\), \(\delta=1/3\), \(pq/\delta^2=2\), and
\(d/\delta=3\).  Substitution gives
\[
\begin{aligned}
 \widehat U_\rho(94,95)
   &=\tfrac12(-95\rho)+\tfrac12(1-\rho)(2+3)\\[.85ex]
   &=-\frac{28707}{2000}=-14.3535.
\end{aligned}
\]
The expected transformed reward through adoption exceeds this value by
\(\tfrac{288947}{375000}\).

\section{Proofs of the Statewise and Cycle Bounds}
\label{app:bellman}

We prove the statewise bound in \cref{thm:supersolution} and use it
to obtain the cycle bound in \cref{cor:cycle-bound}.  We also give an
independent derivation of the excursion term in \eqref{eq:corrected-potential}.

\paragraph*{Proof of \cref{thm:supersolution}}
For each action other than \textsf{adopt}, the residual is the
current bound minus the expected one-step reward and the expected
bound at the next state.  For \textsf{adopt}, the cycle ends, so
the residual is simply \(U_\rho(s)-g_\rho(s,\textsf{adopt})\).
A nonnegative residual means that the bound covers that action.
\Cref{tab:residuals} separates \textsf{wait} during a public race,
when honest miners may follow either branch, from \textsf{wait}
outside a race.  A race remains active only after an attacker
discovery, so every reachable active state has \(a>h\).

For example, consider \textsf{wait} at \(a=h\) when
\(f\ne\mathsf{active}\).  The action pays no immediate reward.  The next state
is \((a+1,a)\) with probability \(p\) and \((a,a+1)\) with probability \(q\).
Equation~\eqref{eq:corrected-potential} gives
\[
\begin{aligned}
&\begin{aligned}
 U_\rho(a,a)
   &=(1-\rho)\left(\frac{2pq}{\delta^2}+a\right),\\
 U_\rho(a+1,a)
   &=(1-\rho)\left(\frac{2pq}{\delta^2}+a+\frac q\delta\right),\\
 U_\rho(a,a+1)
   &=-\rho(a+1)
\end{aligned}\\
&\qquad\qquad{}+x\biggl[\rho(a+1)+(1-\rho)\left(
    \frac{2pq}{\delta^2}+a+\frac q\delta
  \right)\biggr].
\end{aligned}
\]
Using \(x=p/q\) and \(\delta=q-p\), the residual is
\[
U_\rho(a,a)-pU_\rho(a+1,a)-qU_\rho(a,a+1)
=\delta(a+\rho).
\]
This is the second row of \cref{tab:residuals}.

\begin{table}[!t]
\centering
\caption{Residuals for every action class.}
\label{tab:residuals}
\small
\setlength{\tabcolsep}{3pt}
\renewcommand{\arraystretch}{1.11}
\begin{tabularx}{\linewidth}{@{}llX@{}}
\toprule
Action & State class & Residual\\
\midrule
\textsf{wait} & \(f\ne\mathsf{active},\ a>h\) & \(0\)\\
\textsf{wait} & \(f\ne\mathsf{active},\ a=h\) & \(\delta(a+\rho)\)\\
\textsf{wait} & \(f\ne\mathsf{active},\ h>a\) & \(\rho(q-px^{h-a})\)\\
\addlinespace[2pt]
\textsf{override} & \(a\ge h+2\) & \((1-\rho)p/\delta\)\\
\textsf{override} & \(a=h+1\) & \((1-\rho)p/\delta+\rho\delta\)\\
\addlinespace[2pt]
\textsf{match} & \(a\ge h+1\) & \(0\)\\
\textsf{wait} & \(f=\mathsf{active},\ a\ge h+1\) & \(0\)\\
\textsf{match} & \(a=h\) & \(\delta((1-\gamma)h+\rho)\)\\
\addlinespace[2pt]
\textsf{adopt} & all states & \(U_\rho(a,h)+\rho h\ge0\)\\
\bottomrule
\end{tabularx}
\par\smallskip
\begin{minipage}{\linewidth}
\footnotesize\raggedright
For
\(u\ne\textsf{adopt}\), the residual is
\(U_\rho(s)-\bigl(g_\rho(s,u)+\E[U_\rho(S')\mid s,u]\bigr)\).  For \textsf{adopt}, it is
\(U_\rho(s)-g_\rho(s,\textsf{adopt})\).
\end{minipage}
\end{table}

For \textsf{override}, the action accepts \(h+1\) attacker blocks.  The next
attacker block leads to state \((a-h,0)\), while the next honest block leads
to \((a-h-1,1)\).  Substitution in \cref{eq:corrected-potential} gives the
residual
\[
\begin{aligned}
&U_\rho(a,h)-\bigl((1-\rho)(h+1)\\
&\qquad\qquad{}+pU_\rho(a-h,0)+qU_\rho(a-h-1,1)\bigr)\\
&\quad{}=
  \begin{cases}
  (1-\rho)p/\delta,&a\ge h+2,\\
  (1-\rho)p/\delta+\rho\delta,&a=h+1.
  \end{cases}
\end{aligned}
\]
The remaining substitutions give the other rows of \cref{tab:residuals}.
All residuals are nonnegative, including \textsf{adopt} because
\(U_\rho(a,h)\ge-\rho h\).\qed

\paragraph*{Proof of \cref{cor:cycle-bound}}
Fix a policy \(\pi\) and state \(s\) as in \cref{cor:cycle-bound}.
Write \(\tau=\tau_{\mathsf{adopt}}\) for the number of decisions
through the next \textsf{adopt}.  Let \(S_n\) and \(\mathcal F_n\)
denote the state and the available history after \(n\) decisions.
On \(\{n<\tau\}\), the inequality for the action chosen by \(\pi\)
gives
\[
\E_s^\pi\!\left[
  w_\rho(r_n)
  +\ind_{\{n+1<\tau\}}U_\rho(S_{n+1})
  \,\middle|\,\mathcal F_n
\right]
\le U_\rho(S_n).
\]
For \textsf{adopt}, the indicator sets the term involving \(U_\rho(S_{n+1})\) to zero.

Write \(n\wedge\tau=\min\{n,\tau\}\), and define
\[
Y_n=\sum_{t=0}^{(n\wedge\tau)-1}w_\rho(r_t)
+\ind_{\{n<\tau\}}U_\rho(S_n).
\]
The inequality above gives
\(\E_s^\pi[Y_{n+1}\mid\mathcal F_n]\le Y_n\) before \textsf{adopt}.  After
\textsf{adopt}, the process is constant.  For each fixed \(n\), \(Y_n\) is
integrable because at most \(n\) new blocks have been found.  Thus
\((Y_n)_{n\ge0}\) is an integrable supermartingale.

\paragraph*{Bounded stopping}
Since \(n\wedge\tau\le n\), we can apply the optional sampling theorem
at this bounded stopping time.  With \(Y_0=U_\rho(s)\), we obtain
\[
  \E_s^\pi[Y_n]\le U_\rho(s).
\]

\paragraph*{Passing to the limit}
Since \(\E_s^\pi[\tau]<\infty\), we have \(\tau<\infty\) almost
surely.  Each decision adds one block.  Every accepted block was
either present at the start or found during these decisions, so at
most \(a+h+\tau\) blocks can contribute to the total reward.
The bound \(U_\rho\) grows at most linearly in the branch lengths.
Thus, for some constant \(C=C(p,\rho)\) independent of \(n\),
\[
\left|
  \sum_{t=0}^{(n\wedge\tau)-1}w_\rho(r_t)
\right|
+\ind_{\{n<\tau\}}|U_\rho(S_n)|
\le C\times(1+a+h+\tau).
\]
The right-hand side is integrable.  As \(n\to\infty\), the term
involving \(U_\rho(S_n)\) vanishes and the stopped sum converges to
the total reward through the next \textsf{adopt} almost surely.
Dominated convergence now gives \cref{eq:continuation-bound}.\qed

\paragraph*{An independent derivation of the excursion term}
Suppose the attacker withholds every block.  After each tie, the
probability of returning to a tie is \(p+qx=2p\), so the probability
of no return is \(\delta\).
Start at a tie of height zero.  Let \(K\) be the height of the
last tie, with \(K=0\) if the walk never returns.  Use grid
coordinates \(X,Y\) to count attacker and honest blocks.
Sarenche et al.~\cite[Appendix~F, Lemma~13]{deepgrid} count paths
to \((k,k)\) that avoid the line \(Y=X-r\).  For \(r>k\), all
\(\binom{2k}{k}\) paths avoid this line.  Each has probability
\((pq)^k\).  The tie at height \(k\) is the last one if the walk
never returns.  Hence \(\Prb(K=k)=\delta\binom{2k}{k}(pq)^k\).

Letting \(r\to\infty\) in their Eq.~(51) gives the generating function
\(G(z)=\sum_{k\ge0}\binom{2k}{k}z^k=(1-4z)^{-1/2}\).
We differentiate with respect to \(z\) and evaluate at \(z=pq<1/4\)
to obtain
\[
 \E[K]=\delta\,pq\,G'(pq)=2pq/\delta^2.
\]
Swapping the two branches between consecutive ties preserves the
probability of each path and its gain in height.  Each family in
\cref{fig:payment-repair}(b) contributes half of \(\E[K]\).

\section{Finite-Model Gap and Convergence}
\label{app:gap}

The two finite models differ only in their boundary reward.
We use the probability of reaching the boundary to derive the
gap bound \(B_T\) in \cref{thm:finite-cert} and prove convergence.

In one cycle, let \(A_n,H_n\) count all attacker and honest discoveries and
let \((a_n,h_n)\) be the branch lengths after \(n\) discoveries.  The block
sampled by the ending \textsf{adopt} belongs to the next cycle.
Each discovery changes \(h_n-a_n\) and \(H_n-A_n\) by the same
amount.  Advancing the common tip removes equal numbers of blocks
from both branches or one more from the attacker's branch.  Hence
\begin{equation}
  a_n\le A_n,\qquad
  h_n\le H_n,\qquad
  a_n-h_n\le A_n-H_n.
  \label{eq:raw-invariants}
\end{equation}

We bound the probability of reaching the limit on each branch.
Write
\[
  C_{\mathrm{exc}}=\frac{2pq}{\delta^2},\quad
  z=4pq,\quad c=\sqrt z,\quad y=\frac1{2q}.
\]
Suppose \(a_n=T\ge h_n\).  Then \(m=A_n\ge T\) and \(H_n\le A_n\).
Since \(n\le2m\), the first \(2m\) discoveries include at least
\(m\) attacker blocks, even if the cycle ends before discovery
\(2m\).  The binomial Chernoff bound gives
\[
\begin{gathered}
\Prb(\text{attacker-side boundary})\\
  \le\sum_{m=T}^{\infty}\Prb(\operatorname{Bin}(2m,p)\ge m)
  \le\frac{z^T}{1-z}.
\end{gathered}
\]
If the honest branch reaches \(h=T\) with \(a=T-d<T\), we
have \(n\ge2T-d\) and \(H_n-A_n\le d\).  Applying the exponential
Markov inequality with \(\theta=\tfrac12\log(q/p)\) and summing
over these times gives
\[
\begin{gathered}
\Prb(\text{honest-side boundary with gap }d)\\
  \le\sum_{n\ge2T-d}x^{-d/2}c^n
  =\frac{x^{-d/2}c^{2T-d}}{1-c}.
\end{gathered}
\]
The extra rewards over forced \textsf{adopt} satisfy
\[
\begin{aligned}
  U_\rho(T,h)+\rho h
  &\le C_{\mathrm{exc}}+\frac{qT}{\delta},\\
  U_\rho(T-d,T)+\rho T
  &\le x^d\left(T+C_{\mathrm{exc}}+\frac{pd}{\delta}\right).
\end{aligned}
\]
We weight each extra reward by the corresponding probability bound
and sum over \(d\ge1\).  Using \(x^{d/2}c^{2T-d}=z^Ty^d\), we
obtain the following bound on the expected extra reward.
\[
\begin{aligned}
 &B_T=z^T\biggl[\frac{C_{\mathrm{exc}}+qT/\delta}{1-z}\\
 &\qquad\qquad{}+\frac{1}{1-c}\left((T+C_{\mathrm{exc}})\frac{y}{1-y}
    +\frac p\delta\frac{y}{(1-y)^2}\right)\biggr].
\end{aligned}
\]
For fixed \(p<1/2\), this is \(O(Tz^T)\).
Until adoption, each honest discovery increases \(h-a\) by at least
one.  Thus \(2T\) consecutive honest discoveries force adoption in
either finite model.  Each disjoint group of \(2T\) discoveries has
probability \(q^{2T}>0\) of such a run, so the mean cycle length is
finite.  Under the same stationary policy, both models have the same
cycle length and differ in reward only at the boundary.
Dividing the expected extra reward by the mean cycle length, which is at
least one, gives the average-reward bounds
\[
  0\le \bar g_U(\pi)-\bar g_L(\pi)\le B_T,
\]
where \(\bar g_U,\bar g_L\) are the two policy averages.  Maximizing over
policies proves \cref{eq:finite-gap}.

For convergence, fix a policy in \(\PiCycle\) and force
\textsf{adopt} at level \(T\).  On each finite path, the two
cycles agree for all sufficiently large \(T\).  The truncated
cycle length and absolute reward are bounded by a constant times
one plus the original cycle length, which is integrable.
By dominated convergence, the expected cycle reward and mean
cycle length converge, as does their ratio.  Choosing policies
with average rewards arbitrarily close to \(v_\rho^\infty\)
gives convergence of the lower values.  Since \(B_T\) tends to
zero, the upper values have the same limit.\qed

\section{Reduction to Policies with Finite Mean Cycle Length}
\label{app:bridge}

We show that every policy in \(\PiNext\) selects \textsf{adopt}
with probability one.  We also prove that any such policy with
infinite mean cycle length earns zero relative revenue.

Fix \(\pi\in\PiNext\) and write \(\tau=\tau_{\mathsf{adopt}}\).
Use an infinite sequence of independent block owners, counted as in
\cref{app:gap}.  Let \(A_m,H_m\) count attacker and honest discoveries among
the first \(m\) blocks, and let \(\kappa_0\) be the last time the raw honest
lead is nonpositive:
\[
  Z_m^{\mathrm{raw}}=H_m-A_m,\qquad
  \kappa_0=\sup\{m\ge1:Z_m^{\mathrm{raw}}\le0\}.
\]
Set \(\kappa_0=0\) if no such time exists.  For \(\kappa_0\ge n\),
the lead must be nonpositive at some \(m\ge n\).  Summing the Chernoff
bounds over these times, with \(c=2\sqrt{pq}<1\), gives
\[
\begin{gathered}
\Prb(\kappa_0\ge n)
  \le\sum_{m=n}^{\infty}\Prb(Z_m^{\mathrm{raw}}\le0)
  \le\frac{c^n}{1-c},\\
  \E[\kappa_0]\le\frac{c}{(1-c)^2}.
\end{gathered}
\]

After \(m\) discoveries, let \(R_m^A\) count the attacker blocks
accepted before the next action.  The transition rules give
\[
  h_m-a_m\ge Z_m^{\mathrm{raw}},\qquad R_m^A+a_m\le A_m.
\]
Every reachable \(\mathsf{active}\) state has \(a>h\).  After \(\kappa_0\), only
\textsf{wait} and \textsf{adopt} are feasible.

A policy that never adopts must wait forever after \(\kappa_0\).
We cannot tell at the time whether the lead will ever be
nonpositive again.  Thus \(\kappa_0\) is not a stopping time.  We condition instead on the
state \(Q_n\) after a fixed number \(n\) of decisions.  Let
\(\sigma_{\mathrm{nonwait}}\) be the time to the next action other
than \textsf{wait}.  Stationarity and SSZ's finite mean condition give
\[
\begin{gathered}
\Prb(\text{only \textsf{wait} is selected after time }n)\\
  =\sum_s\Prb(Q_n=s)\Prb_s(\sigma_{\mathrm{nonwait}}=\infty)=0.
\end{gathered}
\]
A countable union over \(n\) proves that \textsf{adopt} is selected with
probability one.  Any reachable starting state adds only a fixed offset to
the raw lead, so the same argument applies there.

Let \(R_A\) and \(R_H\) count accepted attacker and honest blocks in
the cycle.  A transition that pays the attacker starts from
\(a_m\ge h_m\), so \(Z_m^{\mathrm{raw}}\le0\) and \(m\le\kappa_0\).
An action may credit several blocks at once, but each must already
have been found and can be counted only once.  Hence
\[
  R_A\le \kappa_0+1,\qquad \E[R_A]<\infty.
\]
Only the final \textsf{adopt} credits honest blocks, so \(R_H=h_{\mathrm{end}}\),
where \((a_{\mathrm{end}},h_{\mathrm{end}})\) are the branch lengths just
before that action.  If \(\tau>\kappa_0\), only \textsf{wait} occurs
between discovery \(\kappa_0+1\) and the final \textsf{adopt}.  Each
wait adds one to the sum of branch lengths, and the attacker ends
behind.  Thus
\[
  \tau-(\kappa_0+1)
  \le a_{\mathrm{end}}+h_{\mathrm{end}}
  \le2h_{\mathrm{end}}-1
  =2R_H-1.
\]
The two bounds give \(\tau\le \kappa_0+2R_H\).  If \(\E[\tau]=\infty\),
\(\E[R_H]=\infty\).

Since \textsf{adopt} resets the process, the cycle rewards
\((R_{A,i},R_{H,i})\) are independent and identically distributed.
When \(\E[\tau]=\infty\), the strong law gives, almost surely,
\[
\begin{aligned}
  \frac1n\sum_{i=1}^nR_{A,i}&\longrightarrow\E[R_{A,1}]<\infty,\\
  \frac1n\sum_{i=1}^nR_{H,i}&\longrightarrow\infty.
\end{aligned}
\]
For the second limit, apply the law to \(\min\{R_{H,i},M\}\) for each
positive integer \(M\).  Then let \(M\to\infty\).  The attacker's
cumulative share tends to zero at cycle endpoints.  Since the share
is nonnegative, its lower limit over all decisions is zero, so
\(\REV(\pi)=0\).  Honest mining belongs to \(\PiCycle\)
and earns \(p>0\).  Excluding policies with zero relative revenue
leaves the optimum unchanged.\qed

\section{Proof of Optimal Policy Existence}
\label{app:stationary-attainment}

To prove \cref{thm:stationary-attainment}, we derive a Bellman equation
for the optimal expected transformed reward through the next \textsf{adopt}.
We use this equation to construct a stationary maximizer with finite
mean cycle length.  The optimal revenue is the unique value of \(\rho\)
at which the optimal expected cycle reward is zero.

\subsection{The Optimal Continuation Value}

Fix \(0<p<1/2\) and \(\gamma\in[0,1]\) throughout this appendix.
For \(\rho\in[0,1]\) and a reachable state \(s\), we consider policies
that reach the next \textsf{adopt} in finite mean time.  The optimal
continuation value \(F_\rho(s)\) is the supremum of their expected
transformed rewards through that action.
\[
F_\rho(s)
=
\sup_{\pi:\,\E_s^\pi[\tau_{\mathsf{adopt}}]<\infty}
\E_s^\pi\left[
\sum_{t=0}^{\tau_{\mathsf{adopt}}-1}w_\rho(r_t)
\right].
\]
The sum includes the final \textsf{adopt}.  The policy may depend
on the entire history.  Taking the supremum in
\cref{cor:cycle-bound} gives \(F_\rho(s)\le U_\rho(s)\).

\begin{lemma}[Bellman equation for the continuation value]
\label{lem:bellman-limit}
For every \(\rho\in(0,1)\), \(F_\rho\) is finite and satisfies
\[
\begin{aligned}
&F_\rho(s) ={}\\
&\quad\max_{u\in\mathcal A(s)}
 \begin{cases}
 g_\rho(s,u),&u=\textsf{adopt},\\[0.4ex]
 g_\rho(s,u)+\E\!\left[F_\rho(S')\mid s,u\right],
   &u\ne\textsf{adopt},
 \end{cases}
\end{aligned}
\]
where \(\mathcal A(s)\) is the feasible action set.
\end{lemma}

\begin{proof}
First consider policies that must select \textsf{adopt} within \(n\) more
decisions.  These finite-horizon values increase with \(n\) and are bounded above by
\cref{thm:supersolution}.  From a fixed state with branch lengths
\((a_0,h_0)\), forcing \textsf{adopt} at horizon \(n\) changes the total reward by
at most
\[
  2(a_0+h_0+\tau_{\mathsf{adopt}}+1)
  \ind_{\{\tau_{\mathsf{adopt}}>n\}}.
\]
For any \(\epsilon>0\), choose a policy within \(\epsilon\) of \(F_\rho(s)\).
The mean time to the next \textsf{adopt} is finite, so the displayed
bound is integrable.  It tends to zero almost surely.  By dominated
convergence, forcing \textsf{adopt} at horizon \(n\) preserves the
policy's value in the limit.
Since \(\epsilon\) is arbitrary, the finite-horizon values increase to
\(F_\rho(s)\).  Their recursions
take a maximum over a finite action set, so the limit passes through that
maximum and gives the displayed Bellman equation.
\end{proof}

\subsection{A Maximizer with Finite Mean Cycle Length}

At each state, maximize the right side of the Bellman equation,
choosing \textsf{adopt} whenever it is a maximizer.  We show that
this policy achieves \(F_\rho\) and has finite mean time to adoption.

\begin{lemma}[A stationary maximizer with finite mean cycle length]
\label{lem:maximizer-tail}
Fix \(\rho\in(0,1)\).  At each state, choose one action maximizing the Bellman
equation, preferring \textsf{adopt} whenever it is a maximizer.  The resulting
deterministic stationary policy \(\pi_\rho\) achieves \(F_\rho\) from every
reachable state.  Its time to the next \textsf{adopt} has an exponentially
decaying tail, so its mean is finite.
\end{lemma}

\begin{proof}
Suppose the attacker is behind by \(d=h-a\ge1\).  If \(\pi_\rho\) does not
select \textsf{adopt} there, it must select \textsf{wait}.  Because ties between
maximizing actions are broken in favor of \textsf{adopt}, its \textsf{wait}
value is strictly greater than \(-\rho h\).  In the next display, we omit
the fork labels of the two successor states under \textsf{wait}.
Using \(F_\rho\le U_\rho\) at these states and the \textsf{wait}
residual for \(h>a\) from \cref{tab:residuals} gives
\begin{align*}
 -\rho h &<pF_\rho(a+1,h)+qF_\rho(a,h+1)\\
         &\le U_\rho(a,h)-\rho(q-px^d).
\end{align*}
The \textsf{wait} action pays no immediate reward while the attacker is behind.
Substituting \cref{eq:corrected-potential} and rearranging gives
\begin{equation}
  h>
  \rho qx^{-d}-\rho p
  -(1-\rho)\left(\frac{2pq}{\delta^2}+\frac{pd}{\delta}\right).
  \label{eq:stationary-threshold}
\end{equation}
For fixed \(p,\rho\), the exponential term dominates the linear terms.
Thus, for some \(c_*>0\) and \(d_0\), any state with \(d\ge d_0\) where
\(\pi_\rho\) waits must satisfy
\[
  h\ge c_*x^{-d}.
\]
Taking logarithms and increasing the constant to include \(d<d_0\)
gives the following bound for some \(K_0,K_1>0\).
\begin{equation}
  d\le K_0+K_1\log(1+h).
  \label{eq:log-strip}
\end{equation}

Consider the sequence of block owners before \textsf{adopt}, starting from
\((a_0,h_0,f_0)\).  If \(N_A(n)\) and \(N_H(n)\) count the attacker and honest
discoveries in the first \(n\) transitions, let
\[
\begin{gathered}
\bar A_n=a_0+N_A(n),\qquad \bar H_n=h_0+N_H(n),\\
   Z_n=\bar H_n-\bar A_n,
\end{gathered}
\]
so \(Z_n\) is the raw honest lead.  Let
\(X_n=(a_n,h_n,f_n)\) be the controlled state, and write its deficit as
\(d_n=h_n-a_n\).  The pathwise bounds in
\cref{eq:raw-invariants} give
\[
  d_n\ge Z_n,\qquad h_n\le \bar H_n.
\]
On \(\{\tau_{\mathsf{adopt}}>n+1\}\), the policy does not select
\textsf{adopt} at \(X_n\).
If \(Z_n>0\), we have \(d_n\ge Z_n>0\).  The attacker is behind,
so the policy must select \textsf{wait}.  For a constant \(K_2\),
the bound on the waiting region gives
\begin{align*}
 Z_n\le d_n &\le K_0+K_1\log(1+h_n)\\
 &\le K_2+K_1\log(n+h_0+1).
\end{align*}
If \(Z_n\le0\), the final bound
\(Z_n\le K_2+K_1\log(n+h_0+1)\) holds directly.  Since \(Z_n\) has
positive drift \(q-p\), a Chernoff bound makes remaining below this logarithmic
threshold exponentially unlikely.  After shifting the index, it gives
constants \(c_1,c_2>0\) such that
\[
  \Prb_{\pi_\rho}(\tau_{\mathsf{adopt}}>n)
  \le c_1e^{-c_2n}.
\]
Here the constants depend on the fixed \(p\) and \(\rho\), and \(c_1\) may
also depend on the starting state.  This exponential tail shows that the
mean cycle length under \(\pi_\rho\) is finite.

In the stopped process \(Y_n\) from \cref{app:bellman}, replace
\(U_\rho\) by \(F_\rho\).  The chosen action attains equality in
the Bellman equation, so this process is a martingale.  The inequalities
\(-\rho h\le F_\rho(a,h,f)\le U_\rho(a,h)\) give a bound
linear in the initial branch lengths and the stopping time.  The mean time to adoption is finite, so bounded
stopping and dominated convergence give
\[
  \E_s^{\pi_\rho}\!\left[
    \sum_{t=0}^{\tau_{\mathsf{adopt}}-1}w_\rho(r_t)
  \right]=F_\rho(s).
\]
Thus \(\pi_\rho\) achieves \(F_\rho\) from every reachable state.
\end{proof}

\subsection{From Transformed Reward to Optimal Revenue}

It remains to choose the revenue level \(\rho\).  Let
\(s_A=(1,0,\mathsf{irrelevant})\) and
\(s_H=(0,1,\mathsf{irrelevant})\).  Define the optimal expected reward of a fresh cycle by
\[
  \Phi(\rho):=pF_\rho(s_A)+qF_\rho(s_H).
\]
This expectation averages over the owner of the first block.
Here \(\Phi(\rho)\) is the optimal expected reward per cycle,
whereas \(v_\rho^\infty\) is the optimal average reward per decision.
We seek the value of \(\rho\) at which \(\Phi(\rho)\) changes sign.

\begin{lemma}[Unique zero of the optimal expected cycle reward]
\label{lem:unique-root}
There is a unique \(\rho^*\in(0,1)\) such that \(\Phi(\rho^*)=0\).
\end{lemma}

\begin{proof}
For each policy with finite mean time to adoption, let \(\mu_A\) and
\(\mu_{\mathrm{tot}}\) denote the expected numbers of accepted
attacker blocks and total accepted blocks in a fresh cycle.
Its expected cycle reward is \(\mu_A-\rho\mu_{\mathrm{tot}}\).
Since \(\Phi\) is finite-valued and is the supremum of affine functions of
\(\rho\), it is convex and continuous on \((0,1)\).  The honest-mining
policy publishes attacker blocks immediately and adopts after an honest
block.  Its expected cycle reward, \(\Phi_{\mathrm{hon}}(\rho)\), satisfies
\[
  \Phi_{\mathrm{hon}}(\rho)
  =p\bigl(1-\rho+\Phi_{\mathrm{hon}}(\rho)\bigr)-q\rho
  =\frac{p-\rho}{q}.
\]
Since \(\Phi(\rho)\ge \Phi_{\mathrm{hon}}(\rho)\), we have \(\Phi(\rho)>0\) for
\(0\le\rho<p\).  At \(\rho=1\), the future-reward bound in
\cref{eq:corrected-potential} gives
\[
  U_1(s_A)=0,\qquad U_1(s_H)=-(1-x),
\]
so \(\Phi(1)\le-q(1-x)<0\).  The continuous upper bound
\(pU_\rho(s_A)+qU_\rho(s_H)\) remains negative for \(\rho<1\) close enough to
one.  Continuity gives a zero in \((0,1)\).  Every fresh cycle accepts at
least one block when the first block is honest, so \(\mu_{\mathrm{tot}}\ge q\) for
every policy.
For \(0\le\rho_1<\rho_2\le1\), this gives
\[
  \Phi(\rho_2)\le \Phi(\rho_1)-q(\rho_2-\rho_1).
\]
The slope bound makes the zero unique.  Denote it by \(\rho^*\).
\end{proof}

\paragraph*{Proof of \cref{thm:stationary-attainment}}
Let \(\rho^*\) be the zero from \cref{lem:unique-root}.  The policy
\(\pi_{\rho^*}\) in \cref{lem:maximizer-tail} belongs to \(\PiCycle\)
and satisfies the logarithmic bound on the deficit.
Under \(\pi_{\rho^*}\), cycles are independent and identically
distributed with finite mean length.  The expected cycle reward is
zero, so the accepted block counts \(R_A,R_H\) satisfy
\[
  \frac{\E[R_A]}{\E[R_A+R_H]}=\rho^*.
\]
The denominator is positive.  By the strong law, the revenue share
at cycle endpoints converges to \(\rho^*\) almost surely.  Set
\(\sigma_0=0\) and let \(\sigma_k\) be the end of cycle \(k\).
The number of cycles completed in \(n\) decisions is
\(N(n)=\max\{k:\sigma_k\le n\}\).  The exponential cycle tail in
\cref{lem:maximizer-tail} gives \(n-\sigma_{N(n)}=o(n)\) almost surely, and the
unfinished cycle contributes only \(o(n)\) reward.  Thus the revenue
share converges to \(\rho^*\) over all decision times.  Since the share
lies in \([0,1]\), bounded convergence gives the same value for
\(\REV\), the expected lower limit of this share.

At this root, every policy in \(\PiCycle\) has revenue at most \(\rho^*\).
\Cref{prop:bridge} extends this bound to \(\PiNext\), proving
\(\rho^*=\REV^*(p,\gamma)\).\qed

\section{Proof of the Bellman Sign Certificates}
\label{app:finite-certificates}

To prove \cref{prop:finite-certificates}, we compare the realized
reward plus the bias at the next state with its conditional mean.
Let \(\mathcal G_t\) record the history through the choice of action
\(u_t\) in state \(S_t\), before the next block is found.  Define
\[
\xi_{t+1}
 =
 w_t+b(S_{t+1})
 -\bigl(g_\rho(S_t,u_t)+P_{u_t}b(S_t)\bigr).
\]
By construction,
\(\E[\xi_{t+1}\mid\mathcal G_t]=0\).  Thus \((\xi_{t+1})\) is a bounded
martingale-difference sequence.  Summing the
one-step identities gives
\[
\begin{aligned}
 \sum_{t=0}^{n-1}w_t
 &=\sum_{t=0}^{n-1}\Delta_{\rho,b}(S_t,u_t)\\
 &\quad{}+b(S_0)-b(S_n)+\sum_{t=0}^{n-1}\xi_{t+1}.
\end{aligned}
\]
The finite state space makes \(b\) bounded.  After division by \(n\),
the bias term tends to zero, as does the last sum almost surely
by the martingale strong law.  The residual signs give both bounds.
Part~(b) covers randomized and history-dependent policies because
we check every feasible action.  The argument applies from any
initial state, even if the chain has several recurrent classes.\qed

\section{Verification of Revenue Bounds and Profitability Thresholds}
\label{app:chain-quality}

We verify the revenue comparisons and profitability thresholds
in \cref{sec:downstream}.

\paragraph*{Models and inputs}
We use Zhang and Preneel's transition rules~\cite{zhang2019commoncode}
for Nakamoto consensus (NC), uniform tie breaking (UTB), and
unpredictable deterministic tie breaking (UDTB).  We test the five
cases in \cref{tab:zp} at \(p=0.10,0.15,\ldots,0.45\) and \(T=160\).
At the boundary, their code multiplies the transformed reward by
\(1-\rho\) again.  We change only the reward for \textsf{adopt},
setting it to \(U_\rho\).  Unlike SSZ's finite models, all three allow publication at
the boundary with a strict lead.  In UDTB the fork label determines
which branch wins a tie.  If the attacker's branch wins, the
attacker may also publish \(h\) blocks provided the remaining
branch fits within the limit.

Since \(U_\rho\) is independent of the fork label, \cref{tab:residuals}
applies directly to NC.  UTB allows \textsf{match} in more states,
but its residual depends only on branch lengths and the split of
honest mining power.  In UDTB, summing over fork labels gives the
usual \textsf{wait} and \textsf{override} residuals.  A winning
equal-length publication pays \((1-\rho)h\)
and leaves lengths \((a-h+1,0)\) or \((a-h,1)\) with probabilities
\(p,q\).  By \cref{eq:corrected-potential}, its residual is zero for
\(a>h\) and \(\delta\rho\) for \(a=h\).  It removes equally many
blocks from both branches, preserving the cycle argument.
At the boundary, \textsf{adopt} covers the omitted continuation.
Extra actions can only raise the upper value and remain feasible
in the lower model.

\paragraph*{Revenue bounds}
Let \(r_L\) and \(r_U\) be the values of \(\rho\) at which the optimal
average reward is zero in the lower and upper models, respectively.
By the same sign argument as in \cref{cor:revenue-bracket}, optimal
revenue lies between \(r_L\) and \(r_U\).  A sufficiently long run of honest
discoveries forces adoption and ensures a positive expected block
count per cycle.  The upper boundary reward accounts for at least
\(h\) blocks.  Thus each stationary policy has finite mean cycle
length and its expected cycle reward decreases with \(\rho\).

We bracket each zero by the two sign tests in
\cref{prop:finite-certificates}, with strict inequalities.
We use integer arithmetic with biases rounded to multiples
of \(10^{-12}\) and boundary rewards rounded outward.
For all tested \(p\le0.40\), we certify \(r_U-r_L\le5.2\times10^{-6}\).
\Cref{tab:gap-detail} bounds both the attacker's revenue and the
gap \(r_U-r_L\).  For \cref{tab:zp}, we ran the same solver with
both formulas.

\begin{table}[!ht]
\centering\small
\renewcommand{\arraystretch}{1.12}
\caption{Revenue and gap bounds at \(p=0.45\) and \(T=160\).}
\label{tab:gap-detail}
\setlength{\tabcolsep}{1.5pt}
\begin{tabular*}{\linewidth}{@{\extracolsep{\fill}}lcc@{}}
\toprule
Case & Attacker revenue & Gap\\
\midrule
NC, \(\gamma=0\) & [.6697762, .6731405] & [.0033635, .0033643]\\
NC, \(\gamma=1/2\) & [.7596366, .7615985] & [.0019611, .0019619]\\
NC, \(\gamma=1\) & [.8181816, .8206235] & [.0024411, .0024419]\\
UTB & [.7773915, .7790895] & [.0016972, .0016980]\\
UDTB & [.7774280, .7792961] & [.0018673, .0018681]\\
\bottomrule
\end{tabular*}
\end{table}

\paragraph*{Profitability thresholds}
Honest mining earns \(p\), so we test \(\rho=p\) in
\cref{prop:finite-certificates}.  The endpoints \(L,R\) in
\cref{tab:shares} bracket the profitability threshold.
No policy earns more than \(p\) for \(0<p\le L\), and some policy
does for \(R\le p<1/2\).  For NC with \(\gamma=1\), SM1 earns more
than \(p\) for all \(0<p<1/2\)~\cite[Sec.~5.4]{sapirshtein2015full}.

\begin{table}[!ht]
\centering\small
\caption{Bounds on the mining share needed for profitability.}
\label{tab:shares}
\renewcommand{\arraystretch}{1.1}
\begin{tabular*}{\linewidth}{@{\extracolsep{\fill}}lrrr@{}}
\toprule
Case & \(L\) & \(R\) & \(T\)\\
\midrule
NC, \(\gamma=0\) & .329392 & .329393 & 64\\
NC, \(\gamma=1/2\) & .249999 & .250001 & 36\\
UTB & .232098 & .232099 & 36\\
UDTB & .232098 & .232099 & 36\\
\bottomrule
\end{tabular*}
\end{table}

For each row of \cref{tab:shares}, we verify the two ranges
\(0<p\le L\) and \(R\le p<1/2\) separately.  On each subinterval \([l,u]\),
we interpolate the endpoint biases linearly.  Set \(Q=1-u\),
\(D=1-2u\), and \(C=2uQ/D^2\).
For \(a\ge h\), we bound \(U_p\) from above by
\(q[a+C+u(a-h)/D]\).  For \(d=h-a>0\), we use
\[
  p\left[-h+\frac{u^{d-1}}{Q^d}
  \left(h+QC+\frac{Qud}{D}\right)\right].
\]
Both bounds follow from \cref{eq:corrected-potential} since
\(p/\delta\), \(q/\delta\), and \(p^{d-1}/q^d\) increase with \(p\).

The transition probabilities and interpolated biases are affine in
\(p\).  With these bounds on \(U_p\), the Bellman residuals of
Section~\ref{subsec:bellman-certificates} have quadratic upper bounds
in \(z=(p-l)/(u-l)\).  In the lower model the residuals themselves
are at most quadratic.  We write each polynomial as
\[
  c_0(1-z)^2+2c_1z(1-z)+c_2z^2.
\]
The weights are nonnegative and sum to one.  In each state we
verify \(c_i\le0\) for all \(i\) and every action in the upper model,
and \(c_i>0\) for all \(i\) for a single action in the lower model.
We use integer arithmetic and round upper boundary values upward.

\Cref{tab:shares} lists the truncation levels \(T\) used up to \(p=0.33\).
For \(0.33\le p<1/2\), we verify a common lower bound at \(T=20\).
We omit both \textsf{match} and equal-length publication.
The remaining actions have the same rewards and branch-length
transitions under all three rules.  No monotonicity assumption is
needed.

\end{document}